\pdfoutput=1
\documentclass{article}
\usepackage{arxiv}
\usepackage[numbers,sort&compress]{natbib}
\usepackage[utf8]{inputenc}
\usepackage[T1]{fontenc}
\usepackage{lmodern}
\usepackage{amsmath,amssymb,amsthm}
\usepackage{booktabs}
\usepackage{array}
\usepackage{graphicx}
\usepackage{xcolor}
\usepackage{enumitem}
\usepackage[hyphens]{url}
\usepackage[hidelinks]{hyperref}
\providecommand{\doi}[1]{\href{https://doi.org/#1}{\nolinkurl{https://doi.org/#1}}}

\hypersetup{pdftitle={Reliability Filters for Context-Free Z-Grammars and Z-Pushdown Automata},pdfauthor={Sherzod Turaev, Nor Haniza Sarmin, Wan Heng Fong},pdfkeywords={Z-numbers; weighted context-free grammars; pushdown automata; difference hierarchy; Boolean closure; decidability; fuzzy grammars}}
\newcommand{\DOIprefix}{}   

\theoremstyle{plain}
\newtheorem{theorem}{Theorem}[section]
\newtheorem{lemma}[theorem]{Lemma}
\newtheorem{proposition}[theorem]{Proposition}
\newtheorem{corollary}[theorem]{Corollary}
\theoremstyle{definition}
\newtheorem{definition}[theorem]{Definition}
\newtheorem{example}[theorem]{Example}
\newtheorem{remark}[theorem]{Remark}

\newcommand{\Sig}{\Sigma}
\newcommand{\cg}{\delta}
\newcommand{\sel}{\preceq}
\newcommand{\Lev}{\mathrm{Lev}}
\newcommand{\Ex}{\mathrm{Ex}}
\newcommand{\Filt}{\mathrm{Filt}}
\newcommand{\REG}{\mathrm{REG}}
\newcommand{\LIN}{\mathrm{LIN}}
\newcommand{\CF}{\mathrm{CF}}
\newcommand{\DCFL}{\mathrm{DCFL}}
\newcommand{\RE}{\mathrm{RE}}
\newcommand{\Bool}{\mathrm{Bool}}
\newcommand{\Dk}[1]{\mathrm{D}_{#1}}
\newcommand{\Dom}{\mathrm{D}_{<\omega}}
\newcommand{\wt}{\mathrm{wt}}
\newcommand{\Z}{\mathbb{Z}}
\newcommand{\Fam}{\mathcal{F}}
\newcommand{\Cls}{\mathcal{C}}
\newcommand{\minus}{\mathbin{\setminus}}
\newcommand{\lex}{\le_{\mathrm{lex}}}
\providecommand{\xfnm}[1][]{}

\title{Reliability Filters for Context-Free Z-Grammars and Z-Pushdown Automata}

\author{
  Sherzod Turaev\thanks{Corresponding author. ORCID: 0000-0001-6661-8469.} \\
  Department of Computer Science and Software Engineering \\
  College of Computing and Artificial Intelligence \\
  and Center for Artificial Intelligence and Digital Innovation \\
  UAE University, Al Ain, United Arab Emirates \\
  \texttt{sherzod@uaeu.ac.ae} \\
  \And
  Nor Haniza Sarmin\thanks{ORCID: 0000-0003-4291-5746.} \\
  Department of Mathematical Sciences, Faculty of Science \\
  Universiti Teknologi Malaysia, Johor Bahru, Malaysia \\
  and Department of Mathematics, Faculty of Science and Technology \\
  Universitas Airlangga, Surabaya, Indonesia \\
  \texttt{nhs@utm.my} \\
  \And
  Wan Heng Fong\thanks{ORCID: 0000-0001-8202-4388.} \\
  Department of Mathematical Sciences, Faculty of Science \\
  Universiti Teknologi Malaysia, Johor Bahru, Malaysia \\
  \texttt{fwh@utm.my} \\
}
\date{}

\begin{document}

\maketitle

\begin{abstract}
A Z-number pairs a grade with the reliability of that grade, and weighting the productions of a grammar with such pairs raises the question of how the reliability component should take part in deciding which words a grammar generates. At the regular level this question has been answered: the reliability component leaves the generative capacity of finite automata unchanged, while it makes the selection of a best computation non-monotone. In this paper we study context-free Z-gram\-mars and Z-push\-down automata, whose productions and transitions carry weights in $(0,1]^2$, and we compare three crisp readings of a weighted device: a threshold on the credible grade of the best derivation (the level language), the existence of some derivation passing both a credible-grade test and a reliability test (the existential filter), and the requirement that the selected best derivation pass both tests (the selection filter). We show that only finitely many weights are relevant for any positive threshold, which makes level languages and existential filters context-free. For the selection filter with credible-grade threshold below the reliability threshold, we prove that the class of filters is exactly the finite difference hierarchy over the context-free languages, and over the linear languages for linear Z-gram\-mars. Consequently, linear Z-gram\-mars of ambiguity two generate $\{a^nb^nc^n : n\ge 1\}$ as a filter and the emptiness of filters is undecidable, whereas deterministic and unambiguous devices remain deterministic context-free and context-free, respectively, with decidable emptiness.
\end{abstract}


\section{Introduction}\label{sec:intro}

Formal language theory has long been extended beyond the crisp question of whether a word belongs to a language. Fuzzy grammars, introduced by \citet{LeeZadeh1969} and studied at the context-free level by \citet{Santos1974} and \citet{MizumotoToyodaTanaka1973}, assign each word a degree of membership; probabilistic and weighted grammars \citep{Salomaa1969} attach numbers to productions and combine them along derivations; and the algebraic theory of context-free languages \citep{ChomskySchutzenberger1963}, together with its quantitative extension \citep{DrosteVogler2014}, places all of these weightings in the common framework of semirings \citep{DrosteKuichVogler2009}. In each of these settings a single number describes how strongly a derivation supports a word. In many applications, however, a degree of support is only as useful as the confidence one has in it, and a grammar that reports a high grade obtained from poorly attested evidence may mislead its user more than a grammar that reports a modest grade from well attested evidence. Where the reliability of a graded conclusion should enter a reasoning device, whether as a separate test on some supporting analysis, folded into the grade itself, or applied to the analysis the device prefers, is a question of approximate reasoning before it is one of formal language theory, and the devices studied here make the three answers precise enough to be compared.

The \emph{Z-numbers} of \citet{Zadeh2011} were proposed precisely to keep these two pieces of information apart. A Z-number is a pair whose first component restricts the value of a variable and whose second component measures the reliability of that restriction, and a considerable body of work, starting with the arithmetic of \citet{AlievEtAl2015} and surveyed by \citet{BanerjeePalPal2022}, has developed computation with such pairs, mostly for decision making. The second component is usually a fuzzy probability, but \citet{MassanetRieraTorrens2020} read it as a graded measure of certainty with no probabilistic content, and the scalar pairs of this paper take the same reading. \citet{TuraevSarminFong2026} carried Z-numbers into formal language theory at the regular level. There, a Z-weight is a pair $(a,b)$ of a grade $a$ and a reliability $b$, the product $ab$ is its \emph{credible grade}, and Z-weights form a commutative selective semiring, the \emph{credible-grade semiring}, in which the best of several computations is the one with the largest credible grade, ties being broken by the larger grade. For Z-automata over this semiring they proved a Kleene and Sch\"utzenberger theorem, showed that the regular languages obtained by thresholding both the credible grade and the reliability of the selected computation are regular with decidable emptiness, and observed two semantic phenomena: a reliability filter of a Z-automaton need not be reproducible by any positive scalar reweighting of the same automaton under any threshold, so the reliability component carries information that no single grade does, and selection is non-monotone, since adding a computation may withdraw a word from a filter. Thus, at the regular level, the reliability component changes which words a given automaton retains, whereas the family of languages obtained in this way is still the family of regular languages.

The regular case is, however, a special one, since the regular languages form a Boolean algebra and any comparison between computations that a finite automaton can make is absorbed by that closure. Context-free languages are not closed under complement or intersection, and selection is in essence a comparison between derivations: a word is kept only if its best derivation is reliable, and it is therefore discarded as soon as a more credible but less reliable derivation appears. Several authors have observed that comparisons of this kind can exceed the context-free languages. \citet{InfanteLopezDeRijke2006} showed that keeping only the most probable trees of a probabilistic context-free grammar can yield sets of trees that no context-free grammar generates, \citet{Sogaard2008} obtained $\{a^nb^nc^n\}$ from words whose Viterbi weight lies in a finite set, \citet{Fowler2011} showed that cut-points on the best weight cannot reach this language, and \citet{Visser1997} used reject productions to express differences of context-free languages without identifying the generated class. On the side of automata, \citet{Wotschke1977} introduced degree-languages, defined by comparing a rational measure over the computations of a device with a preselected rational, and located them inside the Boolean closure of the context-free languages. Nevertheless, none of these works considers pair-valued weights with a separate reliability test, and none gives an exact characterization of what a selection mechanism over one-signed weights generates.

In the current research we ask what the reliability component does at the context-free level, and the answer depends on how it is read. When it is read existentially or folded into a threshold on the best credible grade, it does not enlarge the generated family: the resulting languages are context-free. When it is read through selection, it yields exactly the finite difference hierarchy over the context-free languages, which \citet{Yamakami2014} introduced as the Boolean hierarchy over this family, a class that contains non-context-free languages already for linear Z-gram\-mars and whose emptiness problem is undecidable. Deterministic and unambiguous devices, in contrast, stay within the deterministic context-free and context-free languages. The main contributions of the paper are as follows.
\begin{enumerate}[label=(\arabic*),leftmargin=*]
\item We define context-free Z-gram\-mars and Z-push\-down automata with weights in $(0,1]^2$, introduce three crisp readings of them (the level language, the existential filter and the selection filter), prove that the selected value of a word exists even when a word has infinitely many derivation trees, and show that the three readings are nested.
\item We prove that, for every positive credible-grade threshold, only finitely many weights are relevant, and we use this to show that level languages and existential filters are context-free, linear for linear Z-gram\-mars and deterministic context-free for deterministic Z-push\-down automata.
\item We characterize the selection filter: for credible-grade threshold $\theta$ at least the reliability threshold $\rho$ it coincides with the level language, and for $\theta<\rho$ the class of filters of context-free Z-gram\-mars (respectively linear Z-gram\-mars, Z-push\-down automata) is exactly the finite difference hierarchy $\Dom(\CF)$ (respectively $\Dom(\LIN)$, $\Dom(\CF)$), with the level of the hierarchy bounded by the number of relevant weights.
\item We derive the consequences of this characterization: linear Z-gram\-mars of ambiguity two generate $\{a^nb^nc^n : n\ge 1\}$ as a filter, which no unambiguous Z-gram\-mar does; emptiness and finiteness of filters, which are decidable for context-free languages, are undecidable already for linear Z-gram\-mars, and universality, inclusion, equivalence, regularity and context-freeness of filters are undecidable for them as well, as they are for the linear languages themselves; and the filter class is closed under complement, intersection with regular languages, inverse homomorphisms and reversal, lies inside the Boolean closure of the context-free languages, and properly contains the filter class of linear Z-gram\-mars.
\item We show that deterministic Z-push\-down automata and unambiguous Z-gram\-mars remain tame, with filters that are deterministic context-free and unambiguous context-free, respectively, and with decidable emptiness, and we discuss the questions that the characterization leaves open.
\end{enumerate}

The paper is organized as follows. Section~\ref{sec:related} positions the work against the literature on fuzzy and weighted grammars, pair-valued weights, selection mechanisms and the Boolean closures of context-free languages. Section~\ref{sec:prelim} recalls Z-weights and the credible-grade order, fixes the notions from grammars and automata that we use, and introduces the difference hierarchy. Section~\ref{sec:objects} defines context-free Z-gram\-mars, Z-push\-down automata and their three readings, illustrates selection by an example, and proves the two transfers from weighted context-free theory that the later sections use, between grammars and automata and to Chomsky normal form. Section~\ref{sec:finite} proves the finiteness of relevant weights and derives the context-freeness of level languages and existential filters. Section~\ref{sec:filter} contains the characterization theorem for the selection filter, its consequences for generative capacity and decidability, and the closure properties of the filter class. Section~\ref{sec:det} treats deterministic and unambiguous devices, and Section~\ref{sec:conclusion} reports the computational verification and concludes the paper, with the questions it leaves open.

\section{Related work}\label{sec:related}

\paragraph{Z-numbers and their formal languages}
Z-numbers were introduced by \citet{Zadeh2011} as pairs of a restriction and a reliability, and their arithmetic was developed by \citet{AlievEtAl2015}. The computational theory has since been carried in several directions: \citet{AlievAlizadehHuseynov2015} and \citet{AlievHuseynovZeinalova2016} defined the arithmetic operations for Z-numbers with discrete and with continuous components, respectively, on the basis of Zadeh's extension principle and the probability constraints underlying the reliability component, \citet{AlievPedryczHuseynov2018} studied functions defined on sets of Z-numbers, \citet{AlievPedryczHuseynovEyupoglu2017} developed approximate reasoning with Z-number-valued if-then rules, and \citet{MazandaraniZhao2020} formulated differential equations whose values are Z-numbers. In all of these works a Z-number is a value to be computed with, through arithmetic, functions, rules or equations, and none of them asks which sets of words can be singled out by conditions on the two components of a Z-number attached to the steps of a generating device, so that formal languages remained outside this development. \citet{TuraevSarminFong2026} brought them into formal language theory at the regular level, with the credible-grade semiring, a Kleene and Sch\"utzenberger theorem, regular filters with decidable emptiness, the observation that a reliability filter need not be reproducible by any scalar reweighting of the same automaton, and the non-monotonicity of selection. The present paper uses that algebra unchanged and asks the question one level up in the Chomsky hierarchy. Its answer differs in kind from the regular one: selection is defined exactly as for Z-automata, but the selection filters of context-free Z-gram\-mars include languages that are not context-free.

\paragraph{Fuzzy and weighted grammars}
Fuzzy languages and grammars go back to \citet{LeeZadeh1969}, and context-free fuzzy languages were studied by \citet{Santos1974} and, with $n$-fold grades, by \citet{MizumotoToyodaTanaka1973}. In the context-free max-product grammars of \citet{Santos1974} the production weights range over the nonnegative reals, and a grammar is called strict when its weights lie in $[0,1]$. Two results of that paper frame ours. The cut-point languages of strict grammars are shown there to be exactly the context-free languages, which is the scalar ancestor of Proposition~\ref{prop:levex}, whereas the cut-point languages of unrestricted grammars properly contain the context-free languages, with the witness $\{a^nb^nc^m : n\ge m\ge 1\}$ obtained from productions of weights $2$ and $\tfrac12$. The proper containment therefore rests on weights on both sides of $1$, which Z-weights in $(0,1]^2$ do not have, and the observation of the same paper that cut-point languages are finite when all weights are bounded by some $c<1$ is the scalar form of the role that unit-weight productions play in Lemma~\ref{lem:finite}. Probabilistic and weighted grammars were introduced by \citet{Salomaa1969}, fuzzy context-free $K$-grammars for robust parsing were studied by \citet{Asveld2005}, and the monograph of \citet{MordesonMalik2002} surveys fuzzy automata and languages. In the weighted setting, the algebraic theory of \citet{ChomskySchutzenberger1963}, its quantitative extension by \citet{DrosteVogler2014}, the semiring parsing framework of \citet{Goodman1999} and the handbook of \citet{DrosteKuichVogler2009} underlie the transfers collected in Lemmas~\ref{lem:gramaut} and~\ref{lem:cnf}. Several recent works extend these transfers to more general weight structures. \citet{RahonisTorpari2019} developed weighted context-free grammars over arbitrary bimonoids, without assuming distributivity, and proved a Chomsky and Sch\"utzenberger type theorem for them, while \citet{Kostolanyi2019} gave a unifying treatment of algebraic systems over semirings in which canonical solutions are defined through unambiguous context-free languages assigned to the variables, and established both the equivalence of these systems with pushdown automata and a Chomsky and Sch\"utzenberger theorem over summation semirings. On the automaton side, \citet{DrosteDziadekKuich2019} gave a normal form for semiring-weighted pushdown automata, the simple reset pushdown automata, which have no $\varepsilon$-moves and change the stack by at most one symbol per step and still recognize all algebraic series, and \citet{HerrmannVoglerDroste2019} studied weighted automata with storage over unital valuation monoids, with pushdown storage as a special case, obtaining closure properties, a Chomsky and Sch\"utzenberger theorem, and the result that the recognized series are step functions whenever the weight structure is idempotent, locally finite and sequential. Since the credible-grade structure is a semiring, Lemmas~\ref{lem:gramaut} and~\ref{lem:cnf} are instances of the semiring case of these transfers, and the finiteness of the set of relevant weights above a positive threshold in Lemma~\ref{lem:finite} plays, in our setting, the role of such a step-function phenomenon. In the fuzzy setting, \citet{XingQiuLiu2009} developed context-free grammars and pushdown automata valued in complete residuated lattices, with normal forms and the equivalence of the two devices, \citet{DoostfatemehKremer2005} reexamined the semantics of fuzzy finite automata and their membership values, \citet{Li2008} studied the approximation and the robustness of fuzzy finite automata, \citet{Nguyen2023} studied fuzzy simulations and bisimulations between fuzzy automata, \citet{WangZhaoHeHanLi2023} proved that the acceptance modes of fuzzy pushdown automata over complete residuated lattices are equivalent, whether acceptance is by final state or by empty stack, with or without fuzzy initial states, and in their $\varepsilon$-free variants, and \citet{GhoraniGarhwalMoghari2022} established a pumping lemma for lattice-valued pushdown and tree pushdown automata together with the closure of lattice-valued context-free languages under union, concatenation, star, homomorphism, inverse homomorphism and intersection with lattice-valued regular languages, with the distributivity of the lattice as the key hypothesis. None of these works separates a grade from its reliability, and in all of them a single scalar, or a single element of a semiring or of a lattice, is compared with a threshold.

\paragraph{Pair-valued weights}
The closest pair-valued setting is that of \citet{JinLiLi2013}, who studied intuitionistic fuzzy context-free grammars and pushdown automata, where each word carries a degree of membership and a degree of non-membership computed coordinatewise. Coordinatewise computation does not select a single derivation and does not test the second component of the selected one, and therefore it has no counterpart of our selection filter; in our setting, existential and level readings remain context-free by Proposition~\ref{prop:levex} and Remark~\ref{rem:projection}.

\paragraph{Selection mechanisms}
Several works have observed that restricting attention to the best derivations of a weighted grammar changes what the grammar describes. \citet{InfanteLopezDeRijke2006} showed, by a two-branch construction, that keeping the most probable trees of a probabilistic context-free grammar yields sets of trees that no context-free grammar generates, while the string language is unchanged. \citet{Sogaard2008} considered the words whose Viterbi weight lies in a finite set and obtained $\{a^nb^nc^n\}$ by cancelling the weights $2$ and $\frac12$ on an unambiguous grammar; this is the same cancellation that \citet{Santos1974} had used for his cut-point witness, and it relies on weights above $1$. \citet{Fowler2011} proved that cut-points on the best weight, which are monotone in that weight, cannot give $\{a^nb^nc^n\}$; our reliability test is not monotone in this sense (Example~\ref{ex:selection}), and it does give this language with weights in $(0,1]^2$ (Corollary~\ref{cor:consequences}(i)). \citet{Visser1997} introduced reject productions in syntax definition, noted that they express differences of context-free languages and $\{a^nb^nc^n\}$, and left the generated class open. Theorem~\ref{thm:main} identifies the class exactly for the weighted selection mechanism studied here: it is the finite difference hierarchy over the context-free languages.

\paragraph{Boolean closures and counting acceptance}
The work closest in spirit to ours is that of Wotschke on the Boolean closures of context-free languages. \citet{Wotschke1973} studied the Boolean closures of the deterministic and nondeterministic context-free languages, and \citet{Wotschke1978} showed that the intersection closure of $\CF$ is not closed under complement and that some context-free languages are not Boolean formulas over $\DCFL$. Most relevant is the notion of \emph{degree-languages} of \citet{Wotschke1977}: a word is accepted if and only if its acceptance degree, a rational-valued measure over the computations of the device on the word, is at least a preselected rational. The class of degree-languages over pushdown automata contains the intersection closure and the complements of the context-free languages, is contained in $\Bool(\CF)$, and its members are recognizable as fast as context-free languages. Our filter class sits inside $\Bool(\CF)$ like Wotschke's degree-languages and, like them, contains the complements of the context-free languages (Proposition~\ref{prop:closure}). It is, however, reached by a different mechanism, namely one-signed weights in $(0,1]^2$ and the selection of a single derivation, with no counting of computations, and its exact extent inside $\Bool(\CF)$ is characterized by Theorem~\ref{thm:main} as the difference hierarchy. Whether it contains the intersections of context-free languages, which the degree-languages do, is part of the open question of Proposition~\ref{prop:closure}(c). The hierarchy itself is not new. \citet{Yamakami2014} introduced the Boolean hierarchy over the context-free languages, whose levels are obtained from $\CF$ by alternately intersecting with the complement of a context-free language and uniting with a context-free language, noted that it is closed under complement, and separated its first two levels; its $k$th level coincides with $\Dk{k}(\CF)$, as we verify in Section~\ref{sec:diffhier}. What Theorem~\ref{thm:main} adds to this picture is a generating device, since the languages of the hierarchy turn out to be exactly the selection filters of context-free Z-gram\-mars. We return to the relation between this hierarchy and the intersections of context-free languages after Proposition~\ref{prop:closure}. For the linear languages, \citet{KutribMalcherWotschke2008} studied the closures of $\LIN$ under Boolean operations, showed that the intersection closure and the complementation closure are incomparable, and proved that $\Bool(\LIN)$ is properly contained in $\Bool(\CF)$, with a context-free language of \citet{Terrier1995} as an explicit witness, which we use in Proposition~\ref{prop:closure}(d); we relate the filter class of linear Z-gram\-mars to the families of that paper after Proposition~\ref{prop:closure}. \citet{LiuWeiner1973} established an infinite hierarchy of $k$-fold intersections of context-free languages, the natural analogue for intersections of the strictness question we leave open for differences, \citet{HeilbrunnerSchmitz1991} gave an efficient recognizer for $\Bool(\CF)$, and the Boolean grammars of \citet{Okhotin2004} contain all of these classes. Over the regular languages the difference hierarchy collapses to its first level, because the regular languages form a Boolean algebra, and the question of levels becomes meaningful only for subclasses: \citet{GlasserSchmitzSelivanov2016} give efficient algorithms that decide membership of a given regular language in the levels of Boolean hierarchies over such subclasses. Over $\CF$, in contrast, already the first level cannot be recognized, since context-freeness of a filter is undecidable (Corollary~\ref{cor:consequences}(ii)).

\paragraph{Preimages of weights in weighted automata}
\citet{DrosteFulopKoszoVogler2022} proved that every weighted tree automaton over a past-finite monotonic strong bimonoid has the preimage property, that is, the preimage of each weight is a recognizable tree language, and characterized the automata whose image is finite. Lemma~\ref{lem:exact} is a relative of the preimage property at the level of yields and for pushdown devices: for each weight in the finite set of relevant weights, the words having a derivation of exactly that weight form a context-free language. The credible-grade structure itself is not past-finite, since infinitely many weights lie below every weight in the selection order and infinitely many lie above every weight other than the unit. For a fixed Z-gram\-mar, however, the multiplicative monoid generated by its finitely many production weights has only finitely many elements of credible grade at least any given positive bound, so that it becomes past-finite when the order is reversed, and this is the content of Lemma~\ref{lem:finite}. The decision problem attached to finiteness of the image was settled negatively by \citet{DrosteFulopKoszo2023}, who showed that the finite-image property of weighted finite automata is undecidable over computable ordered semirings, even for deterministic automata, and over computable commutative past-finite monotonic strong bimonoids. In our setting no such decision problem arises, because the set of relevant weights above a positive threshold is finite for every Z-gram\-mar by Lemma~\ref{lem:finite}, and the undecidability results we obtain concern the filtered languages themselves, such as their emptiness and universality, rather than the set of weights.

\paragraph{Undecidability and decidability sources}
Our undecidability results rest on the classical results of \citet{BarHillelPerlesShamir1961}, on the languages of the Post correspondence problem in the form given by \citet{HopcroftMotwaniUllman2006}, on the characterization of the linear languages by one-turn pushdown automata \citep{GinsburgSpanier1966}, and on the general theorem of \citet{Greibach1968}; the undecidability of inclusion for deterministic context-free languages is due to \citet{Friedman1976}. The decidability results for deterministic devices rest on the regularity test of \citet{Valiant1975} and on the decidability of equivalence proved by \citet{Senizergues2001}.

\section{Preliminaries}\label{sec:prelim}

\subsection{Z-weights and the credible-grade order}\label{sec:zweights}

A \emph{Z-weight} is a pair $z=(a,b)\in(0,1]^2$, where $a$ is the \emph{grade} of $z$ (the restriction component of a Z-number) and $b=b_z$ is its \emph{reliability}. The \emph{credible grade} of $z$ is $\cg(z)=ab$. Z-weights are multiplied componentwise, $(a,b)(a',b')=(aa',bb')$, and the unit is $1=(1,1)$. Since both components lie in $(0,1]$, a product of Z-weights is a Z-weight, and a Z-weight different from $1$ has credible grade strictly smaller than $1$. The constructions of this paper hold for arbitrary real components; wherever decidability or running time is asserted, the weights and the thresholds are assumed to be rational numbers (any effectively ordered subfield of the reals would do), so that products and comparisons can be carried out exactly.

The \emph{selection order} on Z-weights is defined by
\[
z\sel z' \quad\text{if and only if}\quad (ab,\,a)\lex(a'b',\,a'),
\]
where $z=(a,b)$, $z'=(a',b')$ and $\lex$ is the lexicographic order on pairs of reals. Thus a weight is better than another if its credible grade is larger, and, among weights with equal credible grade, if its grade is larger. The selection order is total on $(0,1]^2$: if $ab=a'b'$ and $a=a'$, then $b=b'$ because $a>0$, so two weights that are equivalent in both keys are equal. Consequently every finite nonempty set of Z-weights has a unique maximum. We adjoin a zero element $0$, which lies below every Z-weight in the selection order, and set $\cg(0)=0$. On $\Z=(0,1]^2\cup\{0\}$ we take as addition the maximum in the selection order, $z+z'=\max_{\sel}\{z,z'\}$, and as multiplication the componentwise product, extended by $0z=z0=0$. Lemma~\ref{lem:semiring} below shows that this is a commutative selective semiring, the \emph{credible-grade semiring} of \citet{TuraevSarminFong2026}, where it is obtained as a quotient of $[0,1]^2$ that identifies every pair with a zero component with the zero element. It is selective in the sense of \citet{GondranMinoux2008}, and its nearest relative in parsing is the Viterbi-derivation semiring of \citet{Goodman1999}.

\begin{remark}[Compatibility]\label{rem:compat}
If $z\sel z'$, then $zu\sel z'u$ for every Z-weight $u$. Indeed, for $z=(a,b)$, $z'=(a',b')$ and $u=(c,d)$ the keys of $zu$ and $z'u$ are $(abcd,\,ac)$ and $(a'b'cd,\,a'c)$, which are obtained from $(ab,a)$ and $(a'b',a')$ by multiplying the first coordinates by $cd>0$ and the second coordinates by $c>0$, and such scalings preserve the lexicographic order. This property is used without further mention whenever best values of subderivations are combined.
\end{remark}

\begin{lemma}[The credible-grade semiring]\label{lem:semiring}
$(\Z,+,\cdot,0,1)$ is a commutative selective semiring, and its natural order, in which $z\le z'$ if and only if $z+z'=z'$, is the selection order.
\end{lemma}

\begin{proof}
Extended by $0$ as least element, the selection order is a total order on $\Z$, so its maximum is associative, commutative and selective, with neutral element $0$, and $z+z'=z'$ holds exactly when $z\sel z'$. Multiplication is the componentwise product of reals on $(0,1]^2$, extended by $0$, so it is associative and commutative, has unit $1=(1,1)$, and $0$ is absorbing. For distributivity, $u(z+z')=uz+uz'$ is clear when $u=0$, and when one of $z,z'$ is $0$ both sides equal the product of $u$ with the other. Otherwise, let $z\sel z'$, so that $z+z'=z'$; then $uz\sel uz'$ by Remark~\ref{rem:compat}, hence $uz+uz'=uz'=u(z+z')$. Distributivity from the right follows by commutativity.
\end{proof}

\subsection{Grammars and automata}\label{sec:grammars}

We use standard notions and notation of formal language theory and refer the reader to \citet{HopcroftMotwaniUllman2006} for details. An alphabet is a finite nonempty set $\Sig$; $\Sig^*$ is the set of words over $\Sig$, $\varepsilon$ is the empty word and $\Sig^+=\Sig^*\minus\{\varepsilon\}$. We write $\REG$, $\LIN$, $\CF$, $\DCFL$ and $\RE$ for the families of regular, linear, context-free, deterministic context-free (accepted by final state) and recursively enumerable languages.

A context-free grammar is a quadruple $G=(N,\Sig,P,S)$ with a finite set $N$ of nonterminals, a finite set $P$ of productions $X\to\alpha$ with $X\in N$ and $\alpha\in(N\cup\Sig)^*$, and a start symbol $S\in N$. It is \emph{linear} if every right-hand side contains at most one nonterminal. Every derivation of a terminal word corresponds to a derivation tree, and leftmost derivations and derivation trees are in one-to-one correspondence. The grammar is \emph{unambiguous} if every word has at most one derivation tree, and \emph{$k$-ambiguous} if every word has at most $k$ derivation trees. A pushdown automaton accepts by final state or by empty stack, and both modes define the family $\CF$; a deterministic pushdown automaton accepting by final state defines a language in $\DCFL$.

Two classical facts will be used repeatedly: $\CF$ and $\LIN$ are closed under union, intersection with regular languages, inverse homomorphisms and reversal, but $\CF$ is closed under neither complement nor intersection \citep{BarHillelPerlesShamir1961,HopcroftMotwaniUllman2006}; for $\LIN$ these closure properties follow from its characterization by one-turn pushdown automata \citep{GinsburgSpanier1966}, since the classical constructions on pushdown automata do not add turns. Undecidability results for linear languages will be derived from \emph{Greibach's theorem} \citep{Greibach1968}: if a family of languages is effectively closed under union and under concatenation with regular sets and its universality problem is undecidable, then every property that is nontrivial on the family, holds for all regular languages and is preserved under quotient by a single letter is undecidable on the family.

\subsection{The difference hierarchy}\label{sec:diffhier}

Let $\Fam$ be a family of languages over $\Sig$. For $k\ge 1$, the class $\Dk{k}(\Fam)$ consists of all languages of the form
\[
\bigcup_{j\in J}\,(D_j\minus D_{j-1}),
\]
where $\emptyset=D_0\subseteq D_1\subseteq\cdots\subseteq D_k$ is a chain of languages in $\Fam$ and $J\subseteq\{1,\ldots,k\}$. We call $D_j\minus D_{j-1}$ the \emph{$j$th ring} of the chain, and the indices in $J$ the \emph{good levels}. We set $\Dom(\Fam)=\bigcup_{k\ge 1}\Dk{k}(\Fam)$. Since $\emptyset\in\Fam$ for the families considered here, $\Dk{1}(\Fam)=\Fam$, and $\Dk{k}(\Fam)\subseteq\Dk{k+1}(\Fam)$ for every $k$.

This is the finite part of the difference hierarchy over $\Fam$, a construction that goes back to Hausdorff; we refer the reader to \citet{Kechris1995} for its modern statement in descriptive set theory and to \citet{Selivanov2008} for difference hierarchies over lattices and their role in theoretical computer science. Merging consecutive good levels and consecutive bad levels of a chain does not change the union of the good rings, and after such merging good and bad levels alternate. Reading the merged chain from the top, every language in $\Dom(\Fam)$ can therefore be written in the \emph{alternating normal form}
\[
E_1\minus\bigl(E_2\minus(E_3\minus\cdots)\bigr)=(E_1\minus E_2)\cup(E_3\minus E_4)\cup\cdots,
\qquad E_1\supseteq E_2\supseteq E_3\supseteq\cdots,\quad E_i\in\Fam.
\]

When $\Fam$ is closed under union, as $\CF$ and $\LIN$ are, the chain may be replaced by a \emph{priority list}, that is, by an arbitrary sequence $L_1,\ldots,L_k$ of languages in $\Fam$ together with a set $J\subseteq\{1,\ldots,k\}$ of good indices: a word $w$ belongs to the language defined by the list if some $L_j$ contains $w$ and the least such $j$ is good. Indeed, the languages $D_j=L_1\cup\cdots\cup L_j$ form a chain in $\Fam$ whose $j$th ring is
\[
D_j\minus D_{j-1}=L_j\minus(L_1\cup\cdots\cup L_{j-1}),
\]
and conversely every chain is a priority list. In this form the hierarchy over $\CF$ is the \emph{Boolean hierarchy over the context-free languages} of \citet{Yamakami2014}, whose levels are defined by $\CF_1=\CF$ and, for $k\ge1$,
\[
\CF_{2k}=\{A\minus B : A\in\CF_{2k-1},\ B\in\CF\},\qquad \CF_{2k+1}=\{A\cup B : A\in\CF_{2k},\ B\in\CF\}.
\]
A language of $\CF_k$ is obtained from a context-free language by alternately removing and adding context-free languages, so it is defined by a priority list of length $k$ whose members are listed from the last operation to the first, whose labels alternate and whose last member is good; hence $\CF_k\subseteq\Dk{k}(\CF)$. Conversely, after the merging described above and the removal of a bad last member, every language of $\Dk{k}(\CF)$ is defined by such an alternating list of length at most $k$, and $\CF_j\subseteq\CF_k$ for $j\le k$ because $\emptyset\in\CF$. The two hierarchies therefore coincide level by level, $\CF_k=\Dk{k}(\CF)$.

We write $\Bool(\Fam)$ for the Boolean closure of $\Fam$, the smallest class containing $\Fam$ and closed under union, intersection and complement relative to $\Sig^*$. Every language in $\Dom(\Fam)$ is a Boolean combination of members of $\Fam$, so $\Dom(\Fam)\subseteq\Bool(\Fam)$. Since $\CF$ is closed neither under intersection nor under complement, the exact relation between $\Dom(\CF)$ and $\Bool(\CF)$ is a genuine question, and we return to it in Proposition~\ref{prop:closure}.

\section{Context-free Z-gram\-mars and Z-push\-down automata}\label{sec:objects}

\subsection{Definitions}

\begin{definition}[Context-free Z-gram\-mar]\label{def:zcfg}
A \emph{context-free Z-gram\-mar} $G=(N,\Sig,P,S,\zeta)$ consists of a context-free grammar $(N,\Sig,P,S)$ and a map $\zeta:P\to(0,1]^2$ that assigns a Z-weight $\zeta(p)$ to every production $p\in P$. The \emph{weight} of a derivation tree $t$ of $G$ is
\[
\wt(t)=\prod_{p\text{ occurring in }t}\zeta(p),
\]
the product being taken over all occurrences of productions in $t$. For $w\in\Sig^*$ we let $\Omega_G(w)$ be the set of weights of the derivation trees of $w$, and we write $L(G)$ for the underlying context-free language. The Z-gram\-mar $G$ is \emph{linear}, \emph{unambiguous} or \emph{$k$-ambiguous} if its underlying grammar is.
\end{definition}

Since leftmost derivations and derivation trees correspond one to one and the weight is a product in a commutative monoid, the weight of a derivation does not depend on the order in which productions are applied, and we may speak of derivations and trees interchangeably. The set $\Omega_G(w)$ is nonempty exactly when $w\in L(G)$. It may be infinite: a cycle of chain productions of weight $1$ produces infinitely many trees for the same word, all of the same weight, and cycles of non-unit weight produce infinitely many weights. The following lemma shows that a best weight nevertheless exists.

\begin{lemma}[The value exists]\label{lem:value}
Let $G$ be a context-free Z-gram\-mar and $w\in L(G)$. Then $\Omega_G(w)$ has a maximum in the selection order.
\end{lemma}

\begin{proof}
Let $s=\sup\{\cg(z): z\in\Omega_G(w)\}$; since $\Omega_G(w)$ is nonempty and all credible grades are positive, $s>0$. Apply Lemma~\ref{lem:finite} below with $\theta=s/2\in(0,1]$; the proof of that lemma does not use the present one. It yields a finite set $W_{s/2}$ that contains every weight in $\Omega_G(w)$ of credible grade at least $s/2$. The set $\Omega_G(w)\cap W_{s/2}$ is therefore finite, and it is nonempty because, by the definition of the supremum, some $z\in\Omega_G(w)$ has $\cg(z)>s/2$. Let $z^*$ be its maximum in the total selection order. Every $z\in\Omega_G(w)$ outside this finite set has $\cg(z)<s/2<\cg(z^*)$, hence $z\sel z^*$. Thus $z^*=\max\Omega_G(w)$.
\end{proof}

We call $L_G(w)=\max\Omega_G(w)$ the \emph{value} of $w$ in $G$, and we set $L_G(w)=0$ when $w\notin L(G)$. A derivation tree of $w$ whose weight is $L_G(w)$ is a \emph{selected} tree of $w$. The proof makes clear why the argument has to go through the finitely many relevant \emph{values} rather than through the trees themselves, of which there may be infinitely many. The selected weight $L_G(w)$ is unique, because the selection order is total, whereas a word may have several selected trees, all of the same weight; the readings defined below depend only on the selected weight.

\begin{definition}[Z-push\-down automaton]\label{def:zpda}
A \emph{Z-push\-down automaton} is a pushdown automaton $M$, accepting by final state or by empty stack, whose transitions carry Z-weights. The weight of an accepting computation is the product of the weights of its transitions, $\Omega_M(w)$ is the set of weights of the accepting computations of $M$ on $w$, and the \emph{value} of $w$ is $L_M(w)=\max\Omega_M(w)$ if $\Omega_M(w)\ne\emptyset$ and $L_M(w)=0$ otherwise. The Z-push\-down automaton is \emph{deterministic} if its underlying pushdown automaton is deterministic.
\end{definition}

The maximum exists by the argument of Lemma~\ref{lem:value}, with transitions in place of productions in Lemma~\ref{lem:finite}. The two acceptance modes give the same classes, as in the unweighted case.

\begin{definition}[Regulated languages]\label{def:regulated}
Let $G$ be a context-free Z-gram\-mar and let $\theta,\rho\in(0,1]$. We define
\begin{align*}
\Lev_\theta(G)&=\{\,w\in\Sig^* : \cg(L_G(w))\ge\theta\,\},\\
\Ex_{\theta,\rho}(G)&=\{\,w\in\Sig^* : \text{some } z\in\Omega_G(w) \text{ has } \cg(z)\ge\theta \text{ and } b_z\ge\rho\,\},\\
\Filt_{\theta,\rho}(G)&=\{\,w\in\Sig^* : \cg(L_G(w))\ge\theta \text{ and } b_{L_G(w)}\ge\rho\,\},
\end{align*}
where $b_{L_G(w)}$ is the reliability of the selected weight. We call $\theta$ the \emph{credible-grade threshold} and $\rho$ the \emph{reliability threshold}, $\Lev_\theta(G)$ the \emph{level language}, $\Ex_{\theta,\rho}(G)$ the \emph{existential filter} and $\Filt_{\theta,\rho}(G)$ the \emph{selection filter}, or simply the \emph{filter}, of $G$. The same definitions apply to Z-push\-down automata with $\Omega_M$ and $L_M$ in place of $\Omega_G$ and $L_G$.
\end{definition}

The selection filter is the language $L_{\theta,\rho}$ of \citet{TuraevSarminFong2026} transferred to the context-free level. The three readings differ in where the reliability enters. The level language ignores it except as a factor of the credible grade. The existential filter asks for some derivation that is both credible enough and reliable enough. The selection filter first commits to the best derivation and then asks whether that derivation is reliable, so that the reliability test is applied to the analysis the grammar itself prefers.

\begin{proposition}[The three readings nest]\label{prop:nest}
For every context-free Z-gram\-mar $G$ and all $\theta,\rho\in(0,1]$,
\[
\Filt_{\theta,\rho}(G)\subseteq\Ex_{\theta,\rho}(G)\subseteq\Lev_\theta(G).
\]
If $G$ is unambiguous, then $\Filt_{\theta,\rho}(G)=\Ex_{\theta,\rho}(G)$. The same holds for a Z-push\-down automaton, and the equality holds for a Z-push\-down automaton with at most one accepting computation on each word.
\end{proposition}

\begin{proof}
If $w\in\Filt_{\theta,\rho}(G)$, then the selected weight $L_G(w)\in\Omega_G(w)$ passes both tests and is itself a witness for $w\in\Ex_{\theta,\rho}(G)$. If $w\in\Ex_{\theta,\rho}(G)$ with witness $z$, then $\cg(z)\ge\theta$, and the selected weight, whose credible grade is the largest in $\Omega_G(w)$, satisfies $\cg(L_G(w))\ge\cg(z)\ge\theta$, so $w\in\Lev_\theta(G)$. If $G$ is unambiguous, then $\Omega_G(w)$ has at most one element, which is the selected weight whenever it exists, and the two conditions defining $\Filt$ and $\Ex$ coincide. The argument for Z-push\-down automata is identical.
\end{proof}

Both inclusions can be proper. For the second one, the Z-gram\-mar with the single production $S\to a$ of weight $(1,\tfrac35)$ has, for $\theta=\tfrac12$ and $\rho=\tfrac{9}{10}$, the level language $\{a\}$ and an empty existential filter. For the first one, in our random experiments (Section~\ref{sec:verification}) the chain of inclusions held on all $150$ random Z-gram\-mars tested, and the first inclusion was proper in $2$ of them. The following example shows the mechanism that separates the selection filter from the existential one.

\begin{figure}[t]
\centering
\includegraphics[width=\textwidth]{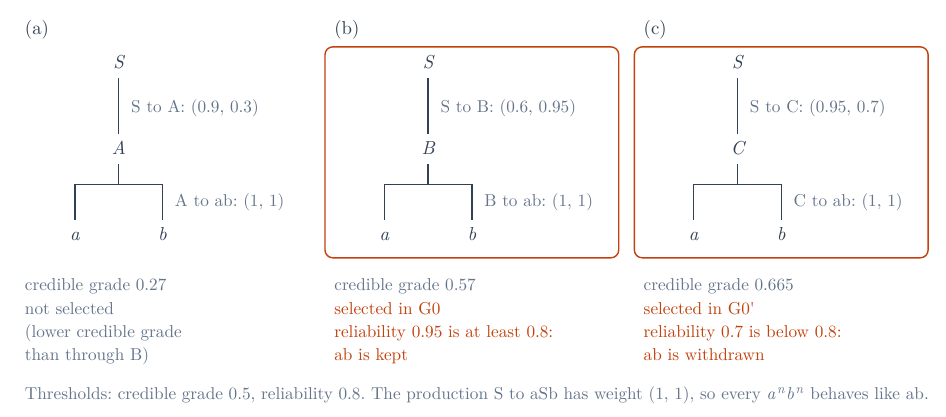}
\caption{Selection and the withdrawal of $\{a^nb^n:n\ge1\}$ in Example~\ref{ex:selection}. In $G_0$ the word $ab$ has two derivation trees, through $A$ with weight $(0.9,0.3)$ and credible grade $0.27$, and through $B$ with weight $(0.6,0.95)$ and credible grade $0.57$; the tree through $B$ is selected and passes the tests $\theta=0.5$, $\rho=0.8$. In $G_0'$ a third tree through $C$, with weight $(0.95,0.7)$ and credible grade $0.665$, becomes the selected tree, and its reliability $0.7<0.8$ withdraws the word. Since $S\to aSb$ has weight $1$, the same happens for every $a^nb^n$.}
\label{fig:selection}
\end{figure}

\begin{example}[Selection and non-monotonicity]\label{ex:selection}
Let $G_0$ be the Z-gram\-mar with productions
\[
\begin{array}{lll}
S\to aSb\ \ (1,1), & S\to A\ \ (0.9,\,0.3), & S\to B\ \ (0.6,\,0.95),\\[2pt]
A\to ab\ \ (1,1), & B\to ab\ \ (1,1). &
\end{array}
\]
The word $ab$ has two derivation trees, shown in Figure~\ref{fig:selection}. The tree through $A$ has weight $(0.9,0.3)$ and credible grade $0.9\cdot 0.3=0.27$; the tree through $B$ has weight $(0.6,0.95)$ and credible grade $0.6\cdot 0.95=0.57$. The selected tree is the one through $B$. For $\theta=0.5$ and $\rho=0.8$ we have $ab\in\Filt_{0.5,0.8}(G_0)$, since $0.57\ge 0.5$ and $0.95\ge 0.8$. Because the production $S\to aSb$ has weight $1$, the word $a^nab\,b^n=a^{n+1}b^{n+1}$ inherits the same two weights for every $n\ge 0$, and therefore
\[
\Filt_{0.5,0.8}(G_0)=\{a^nb^n : n\ge 1\}.
\]
Let $G_0'$ be obtained from $G_0$ by adding the productions $S\to C$ of weight $(0.95,0.7)$ and $C\to ab$ of weight $(1,1)$. Every word $a^nb^n$ now has a third tree, of credible grade $0.95\cdot 0.7=0.665>0.57$, which becomes the selected tree; its reliability $0.7$ is below $\rho=0.8$, and the word is withdrawn. Hence
\[
\Filt_{0.5,0.8}(G_0')=\emptyset,
\]
while $\Lev_{0.5}$ and $\Ex_{0.5,0.8}$ can only grow when productions are added (here they are $\{a^nb^n:n\ge1\}$ for both grammars). The example is the context-free form of \citet{TuraevSarminFong2026}: a more credible but less reliable analysis displaces a well attested one, and the filter withdraws the word. Table~\ref{tab:selection} compares the three branches; since the recursive production has weight $1$, every word $a^nb^n$ with $n\ge1$ has exactly these weights available, so the comparison holds for all $n$ and not only for the words checked in Section~\ref{sec:verification}.
\end{example}

\begin{table}[!h]
\centering
\caption{The branches of Example~\ref{ex:selection} for $\theta=0.5$ and $\rho=0.8$. Each branch is entered through one start production, whose weight is the weight of the whole tree; the branch through $C$ exists only in $G_0'$.}
\label{tab:selection}
\small
\begin{tabular}{lccccc}
\toprule
Branch & Grade & Reliability & Credible grade & Passes both tests & Selected in \\
\midrule
$S\to A$ & $0.9$ & $0.3$ & $0.27$ & no & neither grammar \\
$S\to B$ & $0.6$ & $0.95$ & $0.57$ & yes & $G_0$ \\
$S\to C$ & $0.95$ & $0.7$ & $0.665$ & no & $G_0'$ \\
\bottomrule
\end{tabular}
\end{table}

\subsection{Grammars, automata and normal forms}

The results of the paper are stated for grammars and proved for grammars, and two standard transfers carry them to automata and to parsing. The first says that Z-push\-down automata define the same value functions as context-free Z-gram\-mars; Theorem~\ref{thm:main}(iv) rests on it. The second gives the Chomsky normal form that the cubic-time parser needs. Both are instances of textbook constructions, and we prove only what the weights add, namely that each construction preserves the multiset of derivation weights or, where it cannot, the selected value.

\begin{lemma}[Grammars and automata]\label{lem:gramaut}
The value functions $\Sig^*\to\Z$ defined by context-free Z-gram\-mars are exactly those defined by Z-push\-down automata, with acceptance by final state or by empty stack. More precisely, for each of the four conversions (grammar to automaton, automaton to grammar, final state to empty stack, empty stack to final state) the device obtained satisfies $\Omega'(w)=\Omega(w)$ as multisets for every word $w$, and the conversion from acceptance by empty stack to acceptance by final state preserves determinism.
\end{lemma}

\begin{proof}
\emph{Grammar to automaton.} Let $G=(N,\Sig,P,S,\zeta)$. The classical one-state automaton $M$ keeps a sentential form on its stack with the leftmost symbol on top: it starts with $S$ on the stack, an $\varepsilon$-move replaces a nonterminal $A$ on top by the right-hand side of a production $p=A\to\alpha$, with weight $\zeta(p)$, and a reading move pops a terminal that equals the next input letter, with weight $1$; acceptance is by empty stack. A leftmost derivation of $w$ applies productions $p_1,\dots,p_m$ in a definite order, and the computation of $M$ on $w$ that expands by $p_1,\dots,p_m$ in that order, interleaved with the forced reading moves, is the unique accepting computation of $M$ that applies these expansions; conversely every accepting computation on $w$ expands by the productions of exactly one leftmost derivation of $w$. Since the leftmost derivations of $w$ are in bijection with its derivation trees, and the weight of a computation is the product of the weights of its expansions, which is the weight of the tree, the multiset $\Omega_M(w)$ equals $\Omega_G(w)$.

\emph{Automaton to grammar.} Let $M$ accept by empty stack. The triple construction yields a grammar $G$ with nonterminals $[q,X,q']$ for states $q,q'$ and stack symbols $X$, and, for each transition $\tau$ that reads $x\in\Sig\cup\{\varepsilon\}$ in state $q$, pops $X$ and pushes $Y_1\cdots Y_r$ while moving to state $q_1$, the productions $[q,X,q_{r+1}]\to x\,[q_1,Y_1,q_2]\cdots[q_r,Y_r,q_{r+1}]$ for all choices of $q_2,\dots,q_{r+1}$; give each of these productions the weight of $\tau$. The standard proof that $L(G)=L(M)$ establishes, by induction on the length of computations and on the height of trees, that the derivation trees of $w$ from $[q,X,q']$ are in bijection with the computations of $M$ that start in state $q$ with $X$ alone on the stack, read $w$, and empty the stack ending in state $q'$, the bijection matching each production occurrence with the transition it simulates. Weights are therefore preserved occurrence by occurrence, and with the usual start productions $S\to[q_0,Z_0,q]$ of weight $1$ the multisets $\Omega_G(w)$ and $\Omega_M(w)$ coincide.

\emph{Acceptance modes.} From an automaton $M$ accepting by final state, the standard construction adds a fresh bottom marker below the initial stack, a fresh state $q_e$, and $\varepsilon$-moves from every accepting state of $M$ to $q_e$ and from $q_e$ to itself that pop any symbol; give all added moves weight $1$. An accepting computation of $M$ on $w$, which ends in an accepting state with some stack content, extends in exactly one way to a computation of the new automaton that empties the stack, by moving to $q_e$ and popping, and every emptying computation arises in this way from exactly one accepting computation of $M$, since the only way to reach $q_e$ is from an accepting configuration after the whole input has been read. The added moves have weight $1$, so the two computations have the same weight. If $M$ is deterministic, the new automaton is not deterministic in general, because an accepting configuration may both continue in $M$ and move to $q_e$; this is the usual reason for which deterministic acceptance by empty stack is weaker, and it is why the deterministic statements of this paper are made for acceptance by final state. From an automaton accepting by empty stack, the converse construction adds a bottom marker and a fresh accepting state entered by an $\varepsilon$-move, of weight $1$, as soon as the marker is exposed; emptying computations of $M$ correspond one to one to accepting computations of the new automaton, with the same weight, and determinism is preserved because the marker is exposed at most once along a computation.

In each conversion, a computation that passes through several accepting configurations after the input has been consumed gives several accepting computations, one per configuration, in both devices, so multiplicities are preserved as well.
\end{proof}

\begin{lemma}[Normal form and parsing]\label{lem:cnf}\leavevmode
\begin{enumerate}[label=(\roman*),leftmargin=*]
\item For every context-free Z-gram\-mar $G$ there is a context-free Z-gram\-mar $G'$ in Chomsky normal form, that is, with productions of the forms $A\to BC$ and $A\to a$ only, together with $S'\to\varepsilon$ for a start symbol $S'$ that occurs on no right-hand side if $\varepsilon\in L(G)$, such that $L(G')=L(G)$ and $L_{G'}(w)=L_G(w)$ for every $w\in\Sig^*$.
\item For a context-free Z-gram\-mar $G$ in Chomsky normal form and a word $w$ of length $n\ge1$, the selected value $L_G(w)$ and a derivation tree attaining it can be computed with $O(n^3)$ multiplications and comparisons of Z-weights. Consequently, for every context-free Z-gram\-mar, membership in $\Lev_\theta(G)$ and in $\Filt_{\theta,\rho}(G)$ is decidable in time $O(n^3)$, and membership in $\Ex_{\theta,\rho}(G)$ is decidable in polynomial time.
\end{enumerate}
\end{lemma}

\begin{proof}
Two facts about Z-weights are used throughout. First, multiplication by a Z-weight does not increase the selection key: for $z=(a,b)$ and $u=(c,d)$, the key of $zu$ is $(abcd,\,ac)\le_{\mathrm{lex}}(ab,\,a)$ because $cd\le1$ and $c\le1$, so $zu\sel z$. Second, Remark~\ref{rem:compat}: if $z\sel z'$ then $zu\sel z'u$.

(i) We follow the usual three steps and check that each preserves the selected value of every word.

\emph{Removing $\varepsilon$-productions.} Call $A$ nullable if $A$ derives $\varepsilon$. For nullable $A$ let $e(A)$ be the selected value of $\varepsilon$ from $A$, which exists by Lemma~\ref{lem:value} applied to the grammar with start symbol $A$. It is attained by an $\varepsilon$-tree in which no nonterminal occurs twice on a root-to-leaf path: if $A'$ occurs twice on such a path, replacing the subtree at the upper occurrence by the subtree at the lower one yields an $\varepsilon$-tree from $A$ whose weight is the old weight divided by a product of Z-weights, hence componentwise at least as large, hence at least as large in the selection order. So $e(A)$ is the maximum over finitely many trees, and it is computable. Now form $G_1$: for each production $p=A\to X_1\cdots X_k$ of $G$ and each set $I$ of positions of nullable symbols among $X_1,\dots,X_k$ that is not the whole set of positions, $G_1$ has the production $A\to$ (the word obtained by erasing the $X_i$ with $i\in I$) with weight $\zeta(p)\prod_{i\in I}e(X_i)$; if $S$ is nullable, $G_1$ also has a fresh start symbol $S'$ with the productions $S'\to S$ of weight $1$ and $S'\to\varepsilon$ of weight $e(S)$. Different pairs $(p,I)$ may yield the same production with different weights; since a Z-gram\-mar assigns one weight to each production, we keep in that case the largest of these weights in the selection order, here and in the next step. This does not affect the argument, because the weight kept is still the weight attached to one of the pairs $(p,I)$, and a tree that would use a smaller weight for the same production is dominated, by Remark~\ref{rem:compat}, by the tree that uses the largest one. Then $L(G_1)=L(G)$, and for a nonempty word $w$ the selected values agree: a tree of $G_1$ for $w$ becomes a tree of $G$ of the same weight by reinserting, under each erased position, an $\varepsilon$-tree attaining $e(X_i)$, so $L_G(w)\succeq L_{G_1}(w)$; conversely, in a tree of $G$ for $w$, erase every maximal subtree deriving $\varepsilon$ and replace its weight by the $e$-value of its root, which does not decrease the weight by Remark~\ref{rem:compat} since each erased subtree has weight at most that $e$-value, and the result is a tree of $G_1$ for $w$; hence $L_{G_1}(w)\succeq L_G(w)$. For $w=\varepsilon$ both grammars give $e(S)$.

\emph{Removing chain productions.} For nonterminals $A,B$ of $G_1$, let $c(A,B)$ be the maximum, in the selection order, of the weights of chain derivations $A\Rightarrow A_1\Rightarrow\cdots\Rightarrow B$ that use chain productions only, with $c(A,A)=1$, attained by the empty chain. Since every Z-weight is at most $1$ componentwise, inserting a cycle into a chain cannot increase its weight, so the maximum is attained by a chain without repeated nonterminals and is computable. Form $G_2$: for every non-chain production $B\to\alpha$ of $G_1$ with weight $r$ and every $A$ with a chain to $B$, $G_2$ has $A\to\alpha$ with weight $c(A,B)\,r$, the largest of these weights being kept when several nonterminals $B$ yield the same production. A tree of $G_2$ becomes a tree of $G_1$ of the same weight by expanding each production into a best chain followed by the non-chain production, and a tree of $G_1$ becomes a tree of $G_2$ of weight at least as large by contracting each maximal segment of chain productions and replacing its weight by the $c$-value of its endpoints. So the selected values agree for every word.

\emph{Binary form.} Replace each terminal $a$ in a right-hand side of length at least two by a fresh nonterminal $T_a$ with the production $T_a\to a$ of weight $1$, and split each right-hand side $Y_1Y_2\cdots Y_k$ with $k\ge3$ into $Y_1Z_1$, $Z_1\to Y_2Z_2,\dots$, $Z_{k-2}\to Y_{k-1}Y_k$, giving the original weight to the first production and weight $1$ to the others. Trees correspond one to one with equal weights. The result $G'$ is in Chomsky normal form, generates $L(G)$, and has $L_{G'}(w)=L_G(w)$ for every $w$.

(ii) Let $G$ be in Chomsky normal form and $w=w_1\cdots w_n$ with $n\ge1$. A tree deriving a factor of length $m$ has exactly $2m-1$ internal nodes, so every nonterminal has finitely many trees for every factor, and the selected value over them is a maximum. For $1\le i\le j\le n$ and $A\in N$ let $V[i,j,A]$ be this maximum over the trees from $A$ deriving $w_i\cdots w_j$, or $0$ if there is none. Then $V[i,i,A]$ is the maximum of $\zeta(A\to w_i)$ over the productions $A\to w_i$, and for $i<j$
\[
V[i,j,A]=\max_{\sel}\bigl\{\,\zeta(A\to BC)\,V[i,k,B]\,V[k+1,j,C] \;:\; A\to BC\in P,\ i\le k<j\,\bigr\},
\]
where a product with a factor $0$ is $0$. The recurrence is correct: every tree from $A$ for $w_i\cdots w_j$ has a top production $A\to BC$ and a split position $k$, its weight is $\zeta(A\to BC)$ times the weights of its two subtrees, and by Remark~\ref{rem:compat}, applied once to each factor, this weight is at most $\zeta(A\to BC)V[i,k,B]V[k+1,j,C]$, with equality for the tree assembled from two subtrees attaining $V[i,k,B]$ and $V[k+1,j,C]$. Computing the table in order of increasing $j-i$ takes $O(n^3)$ products and comparisons for a fixed grammar, and recording for each entry the production and split that attain the maximum yields a tree of weight $V[1,n,S]=L_G(w)$. Membership of $w$ in $\Lev_\theta(G)$ and in $\Filt_{\theta,\rho}(G)$ is read off $L_G(w)$, and for an arbitrary context-free Z-gram\-mar the normal form of (i), which preserves $L_G(w)$, is computed once; for $w=\varepsilon$ the value is $e(S)$. For $\Ex_{\theta,\rho}(G)$, by Proposition~\ref{prop:levex} below, $w$ belongs to it if and only if $w\in L(G_z)$ for one of the finitely many annotated grammars $G_z$ of Lemma~\ref{lem:exact} with $\cg(z)\ge\theta$ and $b_z\ge\rho$, and membership in a context-free language is decidable in cubic time.
\end{proof}

\begin{remark}[Further transfers]\label{rem:transfers}
Greibach normal form and the Chomsky and Sch\"utzenberger theorem also hold for context-free Z-gram\-mars, the latter as the instance for the credible-grade semiring of the quantitative theorem of \citet{DrosteVogler2014}; see also \citet{DrosteKuichVogler2009} and, for the semiring-parsing view of (ii) above, \citet{Goodman1999}. Neither is used in this paper, and we do not reprove them.
\end{remark}

\section{Finitely many relevant weights}\label{sec:finite}

The weights of a Z-gram\-mar range over a continuum, and the set of weights of the derivation trees of a single word may be infinite. For a fixed positive threshold on the credible grade, however, only finitely many weights matter. This observation is the engine of all results that follow.

\begin{lemma}[Finiteness]\label{lem:finite}
Let $G$ be a context-free Z-gram\-mar and $\theta\in(0,1]$. If every production of $G$ has weight $1$, put $W_\theta=\{1\}$. Otherwise let $\lambda<1$ be the largest credible grade of a production of weight other than $1$, and let $\ell$ be the largest nonnegative integer $m$ with $\lambda^m\ge\theta$, which exists because $\lambda<1$ and $\theta>0$ and which, for rational $\lambda$ and $\theta$, is found by exact comparisons of rationals, without numerical logarithms. Then every derivation tree of $G$ of credible grade at least $\theta$ contains at most $\ell$ occurrences of productions of weight other than $1$, and so does each of its subtrees. Consequently the set
\[
W_\theta=\bigl\{\,\zeta(p_1)\cdots\zeta(p_m) : 0\le m\le\ell,\ p_1,\ldots,p_m\in P,\ \cg\bigl(\zeta(p_1)\cdots\zeta(p_m)\bigr)\ge\theta\,\bigr\}
\]
is finite and contains the weight of every derivation tree of credible grade at least $\theta$ and the weight of every subtree of such a tree. The same holds for Z-push\-down automata, with transitions in place of productions and prefixes of computations in place of subtrees.
\end{lemma}

\begin{proof}
If all productions have weight $1$, every tree has weight $1\in W_\theta$ and there is nothing to prove. Otherwise, the credible grade is multiplicative, $\cg(zz')=\cg(z)\cg(z')$, and every occurrence of a production of weight other than $1$ multiplies the credible grade by at most $\lambda<1$, while occurrences of productions of weight $1$ do not change the weight at all. A tree $t$ with $m$ occurrences of non-unit productions thus satisfies $\cg(\wt(t))\le\lambda^m$. If $\cg(\wt(t))\ge\theta$, then $\lambda^m\ge\theta$, and $m\le\ell$ by the choice of $\ell$, since the powers of $\lambda$ decrease strictly. The weight of $t$ is the product of the weights of its non-unit occurrences, a product of at most $\ell$ production weights with credible grade at least $\theta$, so $\wt(t)\in W_\theta$.

If $t'$ is a subtree of $t$, then $\wt(t)$ is $\wt(t')$ multiplied by the weights of the remaining occurrences, all of which lie in $(0,1]^2$. Hence $\wt(t')\ge\wt(t)$ componentwise, so $\cg(\wt(t'))\ge\cg(\wt(t))\ge\theta$, and the first part of the argument applies to $t'$. Finally, $W_\theta$ is finite because $P$ is finite and a product of at most $\ell$ factors is determined by the multiset of its factors. More precisely, if $r$ distinct weights other than $1$ occur on the productions of $G$, every element of $W_\theta$ is given by a multiset of size at most $\ell$ over these $r$ weights, the empty multiset giving the unit, and there are $\binom{r+\ell}{\ell}$ such multisets, so that
\[
|W_\theta|\le\binom{r+\ell}{\ell};
\]
the bound remains valid when $r$ counts the non-unit productions instead. For Z-push\-down automata the same argument applies verbatim to the transitions of a computation and its prefixes.
\end{proof}

The bound depends on $\theta$, on $\lambda$ and on the finiteness of $P$, and the proof uses that all weights lie in $(0,1]^2$. For $\theta$ close to $0$ or $\lambda$ close to $1$ the number $\ell$ and the set $W_\theta$ grow, but they remain finite for every fixed positive threshold.

\begin{lemma}[Exact-weight languages]\label{lem:exact}
Let $G$ be a context-free Z-gram\-mar, $\theta\in(0,1]$ and $z\in W_\theta$. The language
\[
A_z(G)=\{\,w\in\Sig^* : z\in\Omega_G(w)\,\}
\]
is context-free, and it is linear when $G$ is linear. For a Z-push\-down automaton $M$, the language $A_z(M)=\{w : z\in\Omega_M(w)\}$ is context-free, and it is deterministic context-free when $M$ is deterministic.
\end{lemma}

\begin{proof}
\emph{Grammars.} We construct a context-free grammar $G_z$ with nonterminals $N\times W_\theta$ and start symbol $(S,z)$. For each production $p:X\to x_0X_1x_1\cdots X_mx_m$ of $G$, with $x_0,\ldots,x_m\in\Sig^*$, nonterminal occurrences $X_1,\ldots,X_m$ and weight $r=\zeta(p)$, and for each tuple $(u_1,\ldots,u_m)\in W_\theta^m$ such that $u=r\,u_1\cdots u_m\in W_\theta$, the grammar $G_z$ has the production
\[
(X,u)\to x_0\,(X_1,u_1)\,x_1\cdots(X_m,u_m)\,x_m .
\]
This is a finite set of productions because $W_\theta$ is finite. By induction on the height of trees, a tree of $G_z$ with root $(X,u)$ is exactly a tree of $G$ with root $X$ and weight $u$, every node of which is annotated with the weight of the subtree below it. Conversely, every tree of $G$ of weight $z$ can be annotated in this way, since by Lemma~\ref{lem:finite} all its subtrees have weights in $W_\theta$. The trees of $G_z$ from $(S,z)$ are therefore exactly the trees of $G$ of weight $z$, annotated, and $L(G_z)=A_z(G)$. Each production of $G_z$ has the same number $m$ of nonterminals as the production of $G$ it comes from, so $G_z$ is linear when $G$ is.

\emph{Automata.} By Lemma~\ref{lem:gramaut} we may assume that $M$ accepts by final state, since the conversion from acceptance by empty stack preserves the multiset of accepting-computation weights and determinism. We construct a pushdown automaton $M_z$ with states $(q,u)$, where $q$ is a state of $M$ and $u\in W_\theta\cup\{\bot\}$, and initial state $(q_0,1)$. A transition of $M$ of weight $r$ from $q$ to $q'$ becomes a transition from $(q,u)$ to $(q',ur)$ if $ur\in W_\theta$, and to $(q',\bot)$ otherwise; the symbol $\bot$ absorbs, so that $(q,\bot)$ moves only to states $(q',\bot)$. The accepting states are $(q_f,z)$ with $q_f$ accepting in $M$. By Lemma~\ref{lem:finite}, every prefix of an accepting computation of weight $z$ has its weight in $W_\theta$, so such a computation is simulated with the exact running weight and ends in $(q_f,z)$; a computation whose running weight ever leaves $W_\theta$ ends in a state with second component $\bot\ne z$. Hence $M_z$ accepts $A_z(M)$. The weight update is a function of the transition taken, so $M_z$ is deterministic whenever $M$ is.
\end{proof}

The automaton construction is the finite-control annotation of the running weight, and the grammar construction is its counterpart on derivation trees; both are possible only because Lemma~\ref{lem:finite} bounds the set of weights that can occur below a relevant tree or along a relevant computation.

\begin{proposition}[Level and existential languages are context-free]\label{prop:levex}
Let $G$ be a context-free Z-gram\-mar and $\theta,\rho\in(0,1]$. Then
\[
\Lev_\theta(G)=\bigcup_{z\in W_\theta}A_z(G)
\qquad\text{and}\qquad
\Ex_{\theta,\rho}(G)=\bigcup\,\{A_z(G) : z\in W_\theta,\ b_z\ge\rho\}.
\]
Both languages are context-free, and linear when $G$ is linear. For a deterministic Z-push\-down automaton both languages are deterministic context-free.
\end{proposition}

\begin{proof}
For the first identity, the selected weight of $w$ has credible grade at least $\theta$ if and only if some tree of $w$ has credible grade at least $\theta$, and by Lemma~\ref{lem:finite} the weight of such a tree lies in $W_\theta$. Conversely, every $z\in W_\theta$ has $\cg(z)\ge\theta$, so $w\in A_z(G)$ implies $\cg(L_G(w))\ge\cg(z)\ge\theta$. The second identity is the definition of $\Ex_{\theta,\rho}(G)$ combined with Lemma~\ref{lem:finite}. Both unions are finite, so the context-freeness and the linearity follow from Lemma~\ref{lem:exact} and the closure of $\CF$ and $\LIN$ under union.

For a deterministic Z-push\-down automaton $M$, the annotated automaton of Lemma~\ref{lem:exact} is a single deterministic pushdown automaton for all $z$ at once, and we let it accept in the states $(q_f,u)$ with $u$ in the required set of weights, namely $W_\theta$ for the level language and $\{u\in W_\theta : b_u\ge\rho\}$ for the existential filter. A deterministic pushdown automaton has a single computation on each word, although after the input has been consumed this computation may pass through several accepting configurations by $\varepsilon$-moves, so that $\Omega_M(w)$ may contain several weights; the annotated automaton accepts $w$ if and only if one of these weights lies in the required set, which is exactly the definition of the level language and of the existential filter. Hence both languages are accepted by final state by a deterministic pushdown automaton and lie in $\DCFL$.
\end{proof}

\begin{remark}[The capacity lives in selection]\label{rem:projection}
The existential filter is therefore never more than context-free, and the same holds for a threshold on any single multiplicative projection $\pi(a,b)=a^{\alpha}b^{\beta}$ of a Z-weight, with $\alpha,\beta\ge0$ not both zero. Since $\pi$ maps Z-weights into $(0,1]$ and $\pi(zz')=\pi(z)\pi(z')$, the Z-gram\-mar $G^{\pi}$ obtained from $G$ by giving each production $p$ the weight $(\pi(\zeta(p)),1)$ assigns to every tree $t$ a weight of credible grade $\pi(\wt(t))$, so the words having a tree $t$ with $\pi(\wt(t))\ge\theta$ form the level language $\Lev_\theta(G^{\pi})$, which is context-free by Proposition~\ref{prop:levex}. Hence one-signed Z-weights add no generative capacity under the existential reading of Definition~\ref{def:regulated} or under the level reading of any such projection. Whatever additional capacity Z-weights provide at the context-free level must come from selection, and the next section measures it exactly.
\end{remark}

\section{The selection filter}\label{sec:filter}

\subsection{The characterization theorem}

\begin{theorem}[Characterization of selection filters]\label{thm:main}
Let $\theta,\rho\in(0,1]$.
\begin{enumerate}[label=(\roman*),leftmargin=*]
\item If $\theta\ge\rho$, then $\Filt_{\theta,\rho}(G)=\Lev_\theta(G)$ for every context-free Z-gram\-mar $G$, and this language is context-free, and linear when $G$ is linear.
\item If $\theta<\rho$, then a language $L$ equals $\Filt_{\theta,\rho}(G)$ for some context-free Z-gram\-mar $G$ if and only if $L\in\Dom(\CF)$, that is,
\[
L=\bigcup_{j\in J}(D_j\minus D_{j-1})
\]
for some chain $\emptyset=D_0\subseteq D_1\subseteq\cdots\subseteq D_k$ of context-free languages and some $J\subseteq\{1,\ldots,k\}$. In this case $\Filt_{\theta,\rho}(G)\in\Dk{k}(\CF)$ with $k=|W_\theta|$, and conversely every language in $\Dk{k}(\CF)$ is the filter of a context-free Z-gram\-mar in which exactly $k$ weight values other than the unit occur.
\item Statement (ii) holds verbatim for linear Z-gram\-mars and $\Dom(\LIN)$.
\item Statement (ii) holds verbatim for Z-push\-down automata.
\end{enumerate}
\end{theorem}

\begin{figure}[t]
\centering
\includegraphics[width=\textwidth]{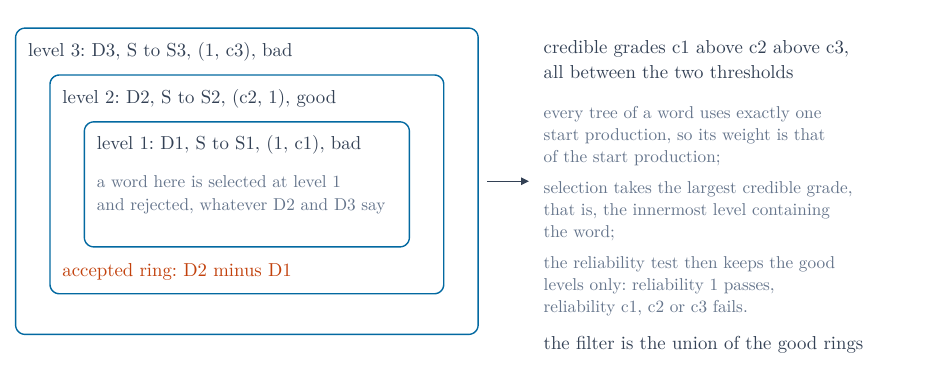}
\caption{The lower-bound construction in the proof of Theorem~\ref{thm:main} for a chain $D_1\subseteq D_2\subseteq D_3$ of context-free languages. Each level $D_j$ is entered through a start production $S\to S_j$ of credible grade $c_j$, with $\rho>c_1>c_2>c_3\ge\theta$; good levels carry weight $(c_j,1)$ and bad levels weight $(1,c_j)$. A word is selected through the innermost level that contains it and is accepted exactly when that level is good, so the filter is the union of the good rings $D_j\minus D_{j-1}$. The figure shows the case $J=\{2\}$.}
\label{fig:chain}
\end{figure}

\begin{proof}
(i) Let $L_G(w)=(a,b)$ with $ab\ge\theta$. Since $a\le 1$, we have $b\ge ab\ge\theta\ge\rho$, so the reliability test is implied by the credible-grade test, and $\Filt_{\theta,\rho}(G)=\Lev_\theta(G)$. The latter is context-free, and linear for linear $G$, by Proposition~\ref{prop:levex}.

(ii) \emph{Upper bound.} Let $G$ be a context-free Z-gram\-mar. Enumerate $W_\theta=\{z_1,z_2,\ldots,z_k\}$ in decreasing selection order, $z_k\sel z_{k-1}\sel\cdots\sel z_1$ with all elements distinct, and set
\[
D_0=\emptyset,\qquad D_j=A_{z_1}(G)\cup\cdots\cup A_{z_j}(G)\quad(1\le j\le k).
\]
Each $D_j$ is context-free by Lemma~\ref{lem:exact} and the closure of $\CF$ under union, and $D_0\subseteq D_1\subseteq\cdots\subseteq D_k$. We claim that the selected weight of $w$ is $z_j$ exactly when $w\in D_j\minus D_{j-1}$. If $L_G(w)=z_j$, then $w\in A_{z_j}(G)\subseteq D_j$, and $w\notin A_{z_i}(G)$ for $i<j$, since otherwise $z_i$, which is strictly better than $z_j$, would belong to $\Omega_G(w)$; hence $w\notin D_{j-1}$. Conversely, if $w\in D_j\minus D_{j-1}$, then $z_j\in\Omega_G(w)$ and no better element of $W_\theta$ belongs to $\Omega_G(w)$; any element of $\Omega_G(w)$ outside $W_\theta$ has credible grade below $\theta\le\cg(z_j)$ by Lemma~\ref{lem:finite}, so $L_G(w)=z_j$. A word whose selected weight has credible grade below $\theta$ lies in no $A_{z}(G)$ with $z\in W_\theta$, and hence in no $D_j$. Therefore
\[
\Filt_{\theta,\rho}(G)=\bigcup_{j\in J}(D_j\minus D_{j-1}),\qquad J=\{\,j : b_{z_j}\ge\rho\,\},
\]
and $\Filt_{\theta,\rho}(G)\in\Dk{k}(\CF)$ with $k=|W_\theta|$. This direction does not use the assumption $\theta<\rho$.

\emph{Lower bound.} Let $\emptyset=D_0\subseteq D_1\subseteq\cdots\subseteq D_k$ be a chain of context-free languages and $J\subseteq\{1,\ldots,k\}$. Since $\theta<\rho$, we can choose numbers
\[
\rho>c_1>c_2>\cdots>c_k\ge\theta .
\]
For each $j$ let $G_j$ be a context-free grammar for $D_j$ with start symbol $S_j$, all productions of weight $1$, and the nonterminal sets of $G_1,\ldots,G_k$ pairwise disjoint. Let $G$ consist of the productions of all $G_j$, a fresh start symbol $S$, and the start productions
\[
S\to S_j\quad\text{with weight}\quad
\begin{cases}
(c_j,\,1) & \text{if } j\in J,\\
(1,\,c_j) & \text{if } j\notin J.
\end{cases}
\]
Both kinds of start productions have credible grade $c_j\ge\theta$. A start production for $j\in J$ has reliability $1\ge\rho$, and a start production for $j\notin J$ has reliability $c_j<\rho$. Every derivation tree of $w$ in $G$ passes through exactly one start production $S\to S_j$, with $w\in D_j$, and its weight is the weight of that start production, since all other productions have weight $1$. Hence $\Omega_G(w)$ consists of the weights of the start productions $S\to S_j$ with $w\in D_j$, and the selected tree of $w$ goes through the least $j$ with $w\in D_j$, which carries the largest credible grade $c_j$ (Figure~\ref{fig:chain}). For this $j$ we have $w\in D_j\minus D_{j-1}$, the credible-grade test is passed, and the reliability test is passed if and only if $j\in J$. Words outside $D_k$ have no derivation. Therefore $w\in\Filt_{\theta,\rho}(G)$ if and only if $w\in D_j\minus D_{j-1}$ for some $j\in J$, that is,
\[
\Filt_{\theta,\rho}(G)=\bigcup_{j\in J}(D_j\minus D_{j-1}).
\]
The $k$ start productions carry $k$ pairwise distinct weights, none equal to the unit, and all other productions have weight $1$.

(iii) In the upper bound, Lemma~\ref{lem:exact} gives linear grammars for the languages $A_z(G)$ when $G$ is linear, and $\LIN$ is closed under union, so the $D_j$ are linear. In the lower bound, each start production $S\to S_j$ has a single nonterminal on its right-hand side, so $G$ is linear when the $G_j$ are.

(iv) By Lemma~\ref{lem:gramaut}, Z-push\-down automata and context-free Z-gram\-mars define the same value functions, hence the same filters.
\end{proof}

The theorem is sharp in both directions. The upper bound shows that the filter of an arbitrary context-free Z-gram\-mar is a finite Boolean combination of a very special shape, a union of rings of a chain of context-free languages, and the lower bound shows that every such combination is realized by a Z-gram\-mar whose weights are concentrated on a single layer of start productions. The condition $\theta<\rho$ is exactly what leaves room for credible grades in the interval $[\theta,\rho)$, so that good and bad branches whose credible grades lie in this interval both pass the credible-grade test and are told apart by reliability alone; when $\theta\ge\rho$ the credible-grade test already forces the reliability test, and the filter collapses to the level language. The construction uses distinct credible grades, but branches of equal credible grade are decided by the tie-breaking rule: the weights $(0.6,1)$ and $(1,0.6)$ have the same credible grade $0.6$, the second is selected because its grade is larger, and for $\theta=0.5$ and $\rho=0.8$ it fails the reliability test, so that a word with these two trees is rejected by the filter although one of its trees passes both tests.

\begin{remark}[Normal form, priority lists and resource]\label{rem:resource}
Merging consecutive good levels and consecutive bad levels of the chain produced by the upper bound gives the alternating normal form of Section~\ref{sec:diffhier}. The level of the hierarchy needed for $\Filt_{\theta,\rho}(G)$ is at most $|W_\theta|$, which by Lemma~\ref{lem:finite} is at most $\binom{r+\ell}{\ell}$, with $r$ the number of distinct weights other than $1$ on the productions of $G$. This bound is not tight, since $W_\theta$ may contain products that are the weight of no derivation tree. A weight $z$ with $A_z(G)=\emptyset$ contributes an empty ring, the emptiness of the context-free language $A_z(G)$ is decidable, and the level is therefore at most the number of weights of $W_\theta$ that are realized by some tree, and after merging at most the number of maximal blocks of consecutive good or consecutive bad realized weights.

In the other direction, the lower-bound construction does not need a chain. For a priority list $L_1,\ldots,L_k$ of context-free languages with good set $J$ (Section~\ref{sec:diffhier}), take grammars $G_j$ for the languages $L_j$ themselves and the same start productions. The selected tree of a word $w$ again goes through the least $j$ with $w\in L_j$, and
\[
\Filt_{\theta,\rho}(G)=\bigcup_{j\in J}\bigl(L_j\minus(L_1\cup\cdots\cup L_{j-1})\bigr).
\]
The class of filters obtained in this way is the same, but grammars for the members of a list can be much simpler than grammars for the unions $D_j$, which matters for ambiguity (Proposition~\ref{prop:det}(c)).

Whether the levels $\Dk{k}(\CF)$ form a strict hierarchy in $k$ is open beyond the first two levels (Section~\ref{sec:conclusion}); it is the question whether the number of distinct weight values is a genuine resource of Z-gram\-mars.
\end{remark}

\subsection{Consequences for generative capacity and decidability}

\begin{corollary}\label{cor:consequences}
Let $\theta<\rho$.
\begin{enumerate}[label=(\roman*),leftmargin=*]
\item Filters of linear Z-gram\-mars include the non-context-free language
\[
\{a^nb^nc^n : n\ge 1\}=\{a^nb^nc^m : n,m\ge1\}\minus\{a^ib^jc^k : i,j,k\ge1,\ j\ne k\}.
\]
\item Membership in a filter is decidable in cubic time. Emptiness, finiteness, universality, inclusion, equivalence, regularity and context-freeness of filters are undecidable already for linear Z-gram\-mars.
\item The level languages and existential filters of context-free Z-gram\-mars are context-free with decidable emptiness, while their selection filters are not context-free in general and have undecidable emptiness.
\end{enumerate}
\end{corollary}

\begin{proof}
(i) Consider the linear Z-gram\-mar with start productions
\[
S\to S_1\ \ (1,\,\tfrac35),\qquad S\to S_2\ \ (\tfrac12,\,1),
\]
and with the following productions, all of weight $1$:
\[
\begin{array}{lll}
S_1\to aS_1\mid aY, & Y\to bYc\mid bBc\mid bCc, & B\to bB\mid b,\qquad C\to cC\mid c,\\[2pt]
S_2\to S_2c\mid Xc, & X\to aXb\mid ab. &
\end{array}
\]
The nonterminal $Y$ generates $\{b^jc^k : j,k\ge1,\ j\ne k\}$, with $B$ supplying a surplus of $b$'s and $C$ a surplus of $c$'s, so that $L(S_1)=\{a^ib^jc^k : i,j,k\ge1,\ j\ne k\}$, and $L(S_2)=\{a^nb^nc^m : n,m\ge1\}$, where $L(A)$ denotes the language generated from a nonterminal $A$. Both component grammars are linear and unambiguous. Let $\theta=\tfrac12$ and $\rho=\tfrac{9}{10}$. The branch through $S_1$ has credible grade $\tfrac35>\tfrac12$ and is selected whenever it is available, with reliability $\tfrac35<\tfrac{9}{10}$, so every word of $L(S_1)$ is rejected. A word of $L(S_2)\minus L(S_1)$ has only the branch through $S_2$, of credible grade $\tfrac12\ge\theta$ and reliability $1\ge\rho$, and is accepted. Hence the filter is $L(S_2)\minus L(S_1)$, which consists of the words $a^nb^nc^m$ with $m=n$, that is, it is $\{a^nb^nc^n : n\ge1\}$, and this language is not context-free \citep{BarHillelPerlesShamir1961}. This is the lower-bound construction of Theorem~\ref{thm:main} in its priority-list form (Remark~\ref{rem:resource}) for the list $L(S_1),L(S_2)$ with $J=\{2\}$, $c_1=\frac35$ and $c_2=\frac12$, and Table~\ref{tab:abc} traces it on short words. The displayed weights serve the single pair $\theta=\frac12$, $\rho=\frac{9}{10}$; for an arbitrary pair $\theta<\rho$, the start productions $S\to S_1$ of weight $(1,c_1)$ and $S\to S_2$ of weight $(c_2,1)$ with $\rho>c_1>c_2\ge\theta$, chosen as in Theorem~\ref{thm:main}, give the same filter.

\begin{table}[t]
\centering
\caption{Selection in the linear Z-gram\-mar of Corollary~\ref{cor:consequences}(i) for $\theta=\frac12$ and $\rho=\frac{9}{10}$. The branch through $S_1$ has weight $(1,\frac35)$ and is selected whenever it is available; the branch through $S_2$ has weight $(\frac12,1)$.}
\label{tab:abc}
\small
\begin{tabular}{llll}
\toprule
Word & Available branches & Selected branch & Filter \\
\midrule
$abc$ & $S_2$ & $S_2$ & accept \\
$abbc$ & $S_1$ & $S_1$ & reject \\
$aabbc$ & $S_1$, $S_2$ & $S_1$ & reject \\
$abcc$ & $S_1$, $S_2$ & $S_1$ & reject \\
$aabbcc$ & $S_2$ & $S_2$ & accept \\
$aabcc$ & $S_1$ & $S_1$ & reject \\
$aaabbbccc$ & $S_2$ & $S_2$ & accept \\
\bottomrule
\end{tabular}
\end{table}

(ii) Membership is decidable in cubic time by Lemma~\ref{lem:cnf}(ii). For the undecidability results we use the languages of the Post correspondence problem in the form given by \citet{HopcroftMotwaniUllman2006}. Fix an instance with lists $A=w_1,\ldots,w_k$ and $B=x_1,\ldots,x_k$ of words over an alphabet $\Gamma$, let $I=\{a_1,\ldots,a_k\}$ be a set of index symbols disjoint from $\Gamma$, and put $\Sig=\Gamma\cup I$. The languages
\[
L_A=\{\,w_{i_1}\cdots w_{i_m}\,a_{i_m}\cdots a_{i_1} : m\ge1\,\},\qquad
L_B=\{\,x_{i_1}\cdots x_{i_m}\,a_{i_m}\cdots a_{i_1} : m\ge1\,\}
\]
are linear, and $L_A\cap L_B$ is the set of solutions of the instance. The language $L_A$ is accepted by a deterministic pushdown automaton that pushes the symbols of $\Gamma$ it reads, on the first index symbol $a_i$ turns to popping and compares the $|w_i|$ topmost symbols with $w_i$ reversed, continues in the same way for every further index symbol, enters a dead state that freezes the stack on any mismatch, on a symbol of $\Gamma$ after an index symbol, or on a premature empty stack, and accepts exactly when the stack has been emptied by the last index symbol. This automaton is one-turn, and the languages accepted by one-turn pushdown automata are exactly the linear languages \citep{GinsburgSpanier1966}. Complementing a deterministic pushdown automaton (by the standard construction, which completes the automaton and swaps accepting and non-accepting states after the last input symbol) does not change its stack behavior, so the complement $\overline{L_A}=\Sig^*\minus L_A$ is accepted by a deterministic one-turn pushdown automaton and is linear; the same holds for $\overline{L_B}$. Hence $M=\overline{L_A}\cup\overline{L_B}$ is linear and $\Sig^*\minus M=L_A\cap L_B$. Solutions are nonempty words, and if $i_1\cdots i_m$ is a solution index sequence then so is $i_1\cdots i_m\,i_1\cdots i_m$, so $L_A\cap L_B$ is either empty or infinite, and whether it is empty is the undecidable Post correspondence problem. Let $M^+=M\minus\{\varepsilon\}$, a linear language with $\Sig^+\minus M^+=L_A\cap L_B$, let $G_M$ be a linear grammar for $M^+$ with start symbol $S_M$, and let $G_\Sig$ with start symbol $S_\Sig$ generate $\Sig^+$. Choose $\rho>c_1>c_2\ge\theta$ and consider the linear Z-gram\-mar with start productions
\[
S\to S_M\ \ (1,\,c_1),\qquad S\to S_\Sig\ \ (c_2,\,1),
\]
all other productions having weight $1$. This is the lower-bound construction for the chain $M^+\subseteq\Sig^+$ with $J=\{2\}$: the level $M^+$ is bad and the level $\Sig^+$ is good, and the filter is $\Sig^+\minus M^+=L_A\cap L_B$.

\emph{Emptiness and finiteness.} The filter is the set of solutions of the instance. It is empty if and only if the instance has no solution, and it is finite if and only if it is empty. Both questions are therefore undecidable, already for linear Z-gram\-mars.

\emph{Universality, inclusion and equivalence.} Let $G'_M$ be a linear grammar for $M$ itself, which contains the empty word since $\varepsilon\notin L_A$. With the single start production $S\to S'_M$ of weight $(c_1,1)$, that is, with the chain $M$ and $J=\{1\}$, the filter is $M$, and $M=\Sig^*$ if and only if $L_A\cap L_B=\emptyset$, that is, if and only if the instance has no solution. Universality of filters is therefore undecidable, and so are inclusion and equivalence, since $\Sig^*$ is the filter of the one-branch linear Z-gram\-mar whose start production $S\to S_{\Sig^*}$ of weight $(c_1,1)$ leads to a linear grammar for $\Sig^*$, and the questions whether this filter is included in, or equal to, the filter $M$ are the universality question for $M$.

\emph{Regularity.} For an arbitrary linear language $M'$ given by a grammar, the one-branch construction yields a linear Z-gram\-mar whose filter is $M'$. Regularity of linear languages is undecidable by Greibach's theorem \citep{Greibach1968}, which applies because $\LIN$ is effectively closed under union and under concatenation with regular sets and, as just shown, has an undecidable universality problem; the theorem asks for undecidable universality over a fixed alphabet, which is obtained from the reduction above by an encoding: for an injective homomorphism $h:\Sig^*\to\{0,1\}^*$, the language $h(M)\cup(\{0,1\}^*\minus h(\Sig^*))$ is linear, because $\LIN$ is effectively closed under homomorphisms and under union with regular languages, and it equals $\{0,1\}^*$ if and only if $M=\Sig^*$. Hence regularity of filters is undecidable for linear Z-gram\-mars.

\emph{Context-freeness.} For an arbitrary linear language $M'\subseteq\Sig^+$ given by a grammar, the chain $M'\subseteq\Sig^+$ with $J=\{2\}$ yields a linear Z-gram\-mar whose filter is $\Sig^+\minus M'$, which is context-free if and only if the complement of $M'$ is context-free, since the two differ at most in the empty word. The property of having a context-free complement holds for all regular languages and is preserved under quotient by a single letter, because quotient commutes with complement and $\CF$ is closed under quotient by regular sets. It is nontrivial on $\LIN$: the linear language $\{a^ib^jc^k : i\ne j\text{ or }j\ne k\}\cup(\{a,b,c\}^*\minus a^*b^*c^*)$ has the complement $\{a^nb^nc^n : n\ge0\}$, which is not context-free. Greibach's theorem, applied to $\LIN$ as in the previous paragraph, shows that this property is undecidable for linear languages, and hence context-freeness of filters is undecidable for linear Z-gram\-mars.

(iii) Proposition~\ref{prop:levex} gives context-free grammars for the level languages and the existential filters, whose emptiness is decidable, and items (i) and (ii) give the remaining statements.
\end{proof}

\begin{remark}[Comparison with the regular level]\label{rem:regular}
At the regular level the level languages and the filters of Z-automata are regular and their emptiness is decidable \citep{TuraevSarminFong2026}. Passing from finite to pushdown control therefore leaves the level languages and the existential filters within the underlying family, with decidable emptiness, and changes only the selection filters, which leave that family and lose decidable emptiness.
\end{remark}

The cubic-time membership in item (ii) and the undecidable emptiness sit side by side without contradiction: the inside algorithm decides, for one word at a time, which derivation is selected, whereas emptiness asks whether \emph{some} word has a reliable selected derivation, and this quantifies over a difference of context-free languages. The reductions use only two branches, so the undecidability is not an effect of many weight values; it arises as soon as one reliable and one less reliable but more credible branch compete. Among the undecidable properties, emptiness and finiteness are the ones that selection changes, since both are decidable for context-free languages. Universality, inclusion, equivalence, regularity and context-freeness are undecidable for filters because every linear language is the filter of a one-branch linear Z-gram\-mar, so that these results are inherited from the linear languages.

\subsection{Closure properties of the filter class}

\begin{proposition}[Closure properties]\label{prop:closure}
Let $\Fam\in\{\CF,\LIN\}$ and let $\Cls=\Dom(\Fam)$, the class of filters of context-free (respectively linear) Z-gram\-mars for $\theta<\rho$.
\begin{enumerate}[label=(\alph*),leftmargin=*]
\item $\Cls$ is closed under complement.
\item $\Cls$ is closed under intersection with regular languages, inverse homomorphisms and reversal.
\item $\Cls$ is contained in $\Bool(\Fam)$ and contains $\Fam$ and the complements of the languages in $\Fam$. The equality $\Cls=\Bool(\Fam)$ holds if and only if $\Cls$ is closed under union, if and only if $\Cls$ is closed under intersection. Whether $\Cls$ is closed under union is left open here; in particular, for $\Fam=\CF$ it is left open whether every intersection of two context-free languages is a filter.
\item The filter class $\Dom(\LIN)$ of linear Z-gram\-mars is properly contained in the filter class $\Dom(\CF)$ of context-free Z-gram\-mars, and the separation is witnessed at the first level: some context-free language is the filter of a context-free Z-gram\-mar but of no linear Z-gram\-mar, and such a language can be given explicitly.
\end{enumerate}
\end{proposition}

\begin{proof}
(a) Let $L=\bigcup_{j\in J}(D_j\minus D_{j-1})$ with chain $\emptyset=D_0\subseteq D_1\subseteq\cdots\subseteq D_k$ in $\Fam$. Then
\[
\Sig^*\minus L=\bigcup_{j\in\{1,\ldots,k\}\minus J}(D_j\minus D_{j-1})\ \cup\ (\Sig^*\minus D_k),
\]
which is the union of the good rings of the chain $D_1\subseteq\cdots\subseteq D_k\subseteq D_{k+1}=\Sig^*$ with good set $(\{1,\ldots,k\}\minus J)\cup\{k+1\}$. Since $\Sig^*\in\Fam$, the complement lies in $\Cls$. In terms of grammars, we flip the reliability of every branch, replacing $(c_j,1)$ by $(1,c_j)$ and conversely, and add a branch for $\Sig^*$ with the smallest credible grade and reliability $1$.

(b) Each of the three operations commutes with union and difference and preserves $\Fam$: for a regular language $R$ we have $(D_j\minus D_{j-1})\cap R=(D_j\cap R)\minus(D_{j-1}\cap R)$, inverse homomorphisms commute with all Boolean operations, and reversal commutes with them as well. Applying the operation to every member of a chain yields a chain in $\Fam$ with the same good levels, whose union of good rings is the image of the original language.

(c) Every language in $\Cls$ is a Boolean combination of members of $\Fam$, so $\Cls\subseteq\Bool(\Fam)$. We have $\Fam=\Dk{1}(\Fam)\subseteq\Cls$, and by (a) the complements of languages in $\Fam$ belong to $\Cls$. If $\Cls$ is closed under union, then, being closed under complement by (a), it is closed under intersection by De Morgan's laws, so it is a Boolean algebra containing $\Fam$ and hence contains $\Bool(\Fam)$; with the first inclusion, $\Cls=\Bool(\Fam)$. Conversely, $\Bool(\Fam)$ is closed under union and intersection. Closure under union and closure under intersection are equivalent by (a) and De Morgan's laws.

(d) The inclusion $\Dom(\LIN)\subseteq\Dom(\CF)$ holds because every chain of linear languages is a chain of context-free languages. By (c) for $\Fam=\LIN$, $\Dom(\LIN)\subseteq\Bool(\LIN)$, and \citet{KutribMalcherWotschke2008} proved that $\Bool(\LIN)$ is properly contained in $\Bool(\CF)$ by exhibiting a context-free language outside $\Bool(\LIN)$ (Corollary 7 in their paper). The witness is the language $L_1L_1$ of \citet{Terrier1995}, where
\[
L_1=\{a^nb^n : n\ge1\}\cup\{a^nb\,x\,a\,b^n : x\in\{a,b\}^*,\ n\ge1\}
\]
is linear. \citet{Terrier1995} showed that $L_1L_1$ is accepted by no one-way real-time cellular automaton, whereas the family of languages accepted by these automata contains $\LIN$ and is closed under union, intersection and complement, and therefore contains $\Bool(\LIN)$. Hence $L_1L_1$ belongs to $\Dk{1}(\CF)=\CF\subseteq\Dom(\CF)$ and not to $\Dom(\LIN)\subseteq\Bool(\LIN)$.
\end{proof}

Item (a) is the closure under complement that \citet{Yamakami2014} notes for the Boolean hierarchy over the context-free languages. On item (c), \citet{Yamakami2014} states the inclusion of the closure of $\CF$ under finite intersection in that hierarchy in the full version of his paper; we were not able to verify the argument given there, and we therefore treat the question as open.

For $\Fam=\LIN$, the results of \citet{KutribMalcherWotschke2008} locate the filter class without deciding the question. These authors show that the finite unions of linear and co-linear languages and the finite intersections of linear and co-linear languages form two incomparable families, where a language is co-linear if its complement is linear, and their separating language is the intersection of a linear language with a co-linear one. It is therefore a difference of two linear languages and belongs to $\Dk{2}(\LIN)$, while its complement belongs to $\Dk{3}(\LIN)$, so that $\Dom(\LIN)$ is contained in neither of the two families. In the other direction, the languages that witness the infinite hierarchy of intersections of linear languages in that paper have linear complements and lie in $\Dk{2}(\LIN)$ as well, and we do not know whether every intersection of two linear languages belongs to $\Dom(\LIN)$.

In our experiments the complement construction of item (a) and the intersection with the regular language of words with an even number of $a$'s in item (b) were checked by exact computation on the instance of Corollary~\ref{cor:consequences}(i) (Section~\ref{sec:verification}).

\begin{table}[!h]
\centering
\caption{Devices against the classes of their level languages and selection filters ($\theta<\rho$) and the decidability of emptiness of filters. Each entry names a class that contains every language of the given kind; for the last two rows of the filter column the class is attained exactly (Theorem~\ref{thm:main}), and for unambiguous Z-gram\-mars both classes sharpen to the unambiguous context-free languages (Proposition~\ref{prop:det}(b)).}
\label{tab:landscape}
\small
\begin{tabular}{@{}>{\raggedright\arraybackslash}p{4.4cm}lll>{\raggedright\arraybackslash}p{3.4cm}@{}}
\toprule
Device & $\Lev_\theta$ & $\Filt_{\theta,\rho}$ & Emptiness of $\Filt$ & Source\\
\midrule
Z-automaton & $\REG$ & $\REG$ & decidable & \citet{TuraevSarminFong2026}\\
Deterministic Z-PDA & $\DCFL$ & $\DCFL$ & decidable & Proposition~\ref{prop:det}(a)\\
Unambiguous Z-gram\-mar & $\CF$ & $\CF$ & decidable & Proposition~\ref{prop:det}(b)\\
Linear Z-gram\-mar & $\LIN$ & $\Dom(\LIN)$ & undecidable & Theorem~\ref{thm:main}, Corollary~\ref{cor:consequences}\\
Context-free Z-gram\-mar or Z-PDA & $\CF$ & $\Dom(\CF)$ & undecidable & Theorem~\ref{thm:main}, Corollary~\ref{cor:consequences}\\
\bottomrule
\end{tabular}
\end{table}

\subsection{The landscape}

\begin{figure}[!h]
\centering
\includegraphics[width=\textwidth]{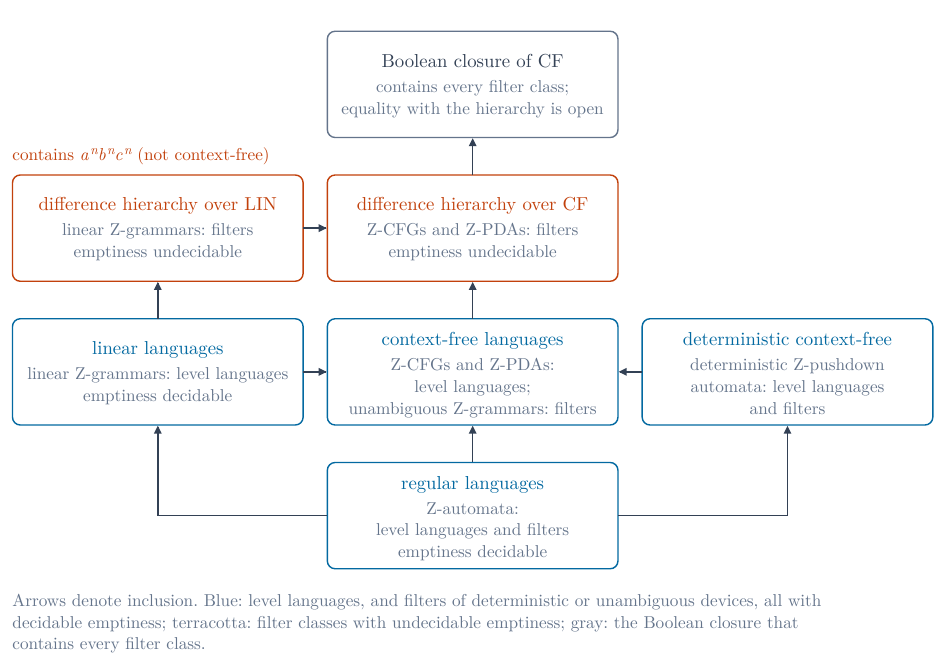}
\caption{The landscape of Table~\ref{tab:landscape} in visual form: Z-automata, deterministic Z-push\-down automata, unambiguous context-free Z-gram\-mars, linear Z-gram\-mars and context-free Z-gram\-mars (equivalently Z-push\-down automata), placed against the class of their level languages, the class of their selection filters for $\theta<\rho$, and the decidability of emptiness of filters.}
\label{fig:landscape}
\end{figure}

Table~\ref{tab:landscape} and Figure~\ref{fig:landscape} summarize where the devices studied here and in \citet{TuraevSarminFong2026} place their level languages and filters. The jump in the filter column from $\DCFL$ and $\CF$ to the difference hierarchies, together with the change from decidable to undecidable emptiness, occurs exactly in the rows where a word may have several derivations or computations whose weights are not comparable componentwise, so that the most credible one need not be the most reliable one.

\section{Deterministic and unambiguous devices}\label{sec:det}

The characterization of Section~\ref{sec:filter} relies on words with several derivations of different weights; the lower-bound construction needs a word in $D_j$ to have one derivation for every level above it. When the device admits at most one computation or derivation per word, selection has nothing to choose from, and the filter falls back into the family of the underlying device.

\begin{proposition}[Deterministic and unambiguous devices]\label{prop:det}\leavevmode
\begin{enumerate}[label=(\alph*),leftmargin=*]
\item For a deterministic Z-push\-down automaton $M$ and all $\theta,\rho\in(0,1]$, the languages $\Lev_\theta(M)$, $\Ex_{\theta,\rho}(M)$ and $\Filt_{\theta,\rho}(M)$ are deterministic context-free. In particular, emptiness, finiteness, universality, regularity and equivalence of filters of deterministic Z-push\-down automata are decidable.
\item For an unambiguous context-free Z-gram\-mar $G$, the level language $\Lev_\theta(G)$ and the filter $\Filt_{\theta,\rho}(G)=\Ex_{\theta,\rho}(G)$ are unambiguous context-free languages, and linear when $G$ is linear; their emptiness and finiteness are decidable. Conversely, every unambiguous context-free language is the filter of an unambiguous Z-gram\-mar.
\item In the lower-bound construction of Theorem~\ref{thm:main}, also in its priority-list form (Remark~\ref{rem:resource}), the ambiguity of the filter grammar is at most the sum of the ambiguities of the grammars $G_j$. Hence every language defined by a priority list of $k$ unambiguous context-free languages is the filter of a $k$-ambiguous Z-gram\-mar. In particular, $\{a^nb^nc^n : n\ge 1\}$ is the filter of a linear Z-gram\-mar of ambiguity two, and by item (b) it is the filter of no unambiguous Z-gram\-mar.
\end{enumerate}
\end{proposition}

\begin{proof}
(a) The statements for $\Lev_\theta(M)$ and $\Ex_{\theta,\rho}(M)$ are Proposition~\ref{prop:levex}. For the filter we show that $\Filt_{\theta,\rho}(M)=\Ex_{\theta,\rho}(M)$. The single computation of $M$ on $w$ may pass through several accepting configurations after the input has been consumed, reached from one another by $\varepsilon$-moves, and $\Omega_M(w)$ consists of the weights of these configurations in the order in which they are reached. Each $\varepsilon$-move multiplies the running weight by a Z-weight, so the weights in this sequence decrease componentwise; the first accepting weight $z_1=(a_1,b_1)$ therefore has the largest credible grade, and if a later weight had the same credible grade it would have the same grade and reliability, so $z_1$ is the selected weight. Both tests, $\cg(z)\ge\theta$ and $b_z\ge\rho$, are monotone in each component, so if $z_1$ fails one of them, every later weight fails it as well. Hence some accepting weight passes both tests if and only if the selected weight does, that is, $\Ex_{\theta,\rho}(M)=\Filt_{\theta,\rho}(M)$, and the filter is deterministic context-free by Proposition~\ref{prop:levex}. The decidability statements are the classical results for $\DCFL$: emptiness and finiteness are decidable for context-free languages, universality reduces to emptiness because $\DCFL$ is effectively closed under complement, regularity is decidable by \citet{Valiant1975}, and equivalence by \citet{Senizergues2001}. Inclusion is not on the list, since it is undecidable already for deterministic context-free languages \citep{Friedman1976}.

(b) The equality $\Filt_{\theta,\rho}(G)=\Ex_{\theta,\rho}(G)$ is Proposition~\ref{prop:nest}. By Proposition~\ref{prop:levex}, $\Ex_{\theta,\rho}(G)$ is the finite union of the exact-weight languages $A_z(G)$ with $z\in W_\theta$ and $b_z\ge\rho$, for which Lemma~\ref{lem:exact} gives context-free (respectively linear) grammars, so it is context-free (respectively linear) and its emptiness and finiteness are decidable; the same holds for $\Lev_\theta(G)$, the union over all $z\in W_\theta$. Both unions are unambiguous. The trees of the annotated grammar $G_z$ are the annotated trees of $G$ of weight $z$, so $G_z$ is unambiguous, and the languages $A_z(G)$ for distinct $z$ are pairwise disjoint, since a word has a single tree in $G$ and hence a single weight. A fresh start symbol $S'$ with the productions $S'\to(S,z)$ for the weights $z$ in question therefore gives an unambiguous grammar for the union. Conversely, an unambiguous grammar in which every production has weight $1$ has its language as level language and as filter.

(c) In the construction of Theorem~\ref{thm:main}, a derivation tree of $w$ consists of one start production $S\to S_j$ followed by a tree of $G_j$ for $w$. The number of trees of $w$ is therefore the sum over $j$ of the number of trees of $w$ in $G_j$, which is at most the sum of the ambiguities of the $G_j$. If all $G_j$ are unambiguous, this number is at most $k$. The count does not use the inclusions between the languages, so it applies to a priority list as well. For the instance of Corollary~\ref{cor:consequences}(i), the grammars with start symbols $S_1$ and $S_2$ are unambiguous, so no word has more than two trees, and the words $a^nb^nc^m$ with $m\ne n$ have exactly two. By item (b), the filter of an unambiguous Z-gram\-mar is context-free, which $\{a^nb^nc^n : n\ge1\}$ is not.
\end{proof}

Proposition~\ref{prop:det} shows that the source of the additional capacity in Theorem~\ref{thm:main} is the competition between derivations of the same word, and not the presence of pair-valued weights as such. Item (c) quantifies this observation from the other side: two competing derivations already suffice to leave the context-free languages, so the boundary between tame and wild filters runs exactly between ambiguity one and ambiguity two. A related but distinct hierarchy was found by \citet{InoueHashimotoSeki2023}, who showed with an extended Ogden lemma that over the tropical semiring the unambiguous, finitely ambiguous, polynomially ambiguous and exponentially ambiguous weighted context-free grammars form a strict hierarchy of expressiveness, and that this hierarchy differs from the ambiguity hierarchy of unweighted context-free grammars. Their hierarchy concerns the weighted series themselves, whereas ours concerns the languages obtained from them by thresholding, and for these languages Proposition~\ref{prop:det} shows that unambiguous Z-gram\-mars stay within the unambiguous context-free languages while ambiguity two already yields $\{a^nb^nc^n\}$. Determining the least ambiguity needed to reach a given level of the hierarchy beyond the second is one of the questions left open in Section~\ref{sec:conclusion}.

\section{Verification and conclusion}\label{sec:conclusion}

\subsection{Verification}\label{sec:verification}

The constructions and examples in the paper were checked by exact rational brute force, and the scripts (\texttt{check\_filters.py}, \texttt{check\_chain.py}, \texttt{check\_extra.py} and \texttt{check\_normal\_form.py}), together with their recorded output, are openly available in Zenodo \citep{TuraevSarminFong2026code}. The linear Z-gram\-mar of Corollary~\ref{cor:consequences}(i), with the productions given there, yields exactly the words $abc$, $a^2b^2c^2$ and $a^3b^3c^3$ among all words of length at most $9$; its two component grammars generate the stated languages with a single derivation tree for each word, and no word has more than two derivation trees in the whole grammar. For the grammars $G_0$ and $G_0'$ of Example~\ref{ex:selection}, the filter for $\theta=0.5$ and $\rho=0.8$ consists of the words $a^nb^n$ up to length $9$ for $G_0$ and is empty for $G_0'$, while the level languages and existential filters of both coincide. The three-level chain construction of Theorem~\ref{thm:main} with good levels $J=\{1,3\}$ yields the predicted language for all words up to length $10$. The fixpoint computation of best values agrees with an exhaustive enumeration of derivation weights on $200$ random Z-gram\-mars without $\varepsilon$-productions and chain productions and $6{,}000$ words (the enumeration bounds the depth of trees by seven, which covers every tree of the words tested), and the inclusions $\Filt\subseteq\Ex\subseteq\Lev$ of Proposition~\ref{prop:nest} hold on $150$ random Z-gram\-mars. The normal form of Lemma~\ref{lem:cnf}(i) and the recurrence of Lemma~\ref{lem:cnf}(ii) were checked on $400$ random Z-gram\-mars with $\varepsilon$-productions and cycles of chain productions, on all words of length at most four over a two-letter alphabet ($12{,}400$ pairs of a grammar and a word), against an independent fixpoint computation of the selected value in the original grammar. The complement construction of Proposition~\ref{prop:closure}(a) was checked on the $\{a^nb^nc^n\}$ instance for all nonempty words up to length $8$, and the construction for intersection with a regular language in Proposition~\ref{prop:closure}(b) up to length $6$. These checks do not replace the proofs; they guard against errors in the concrete weights and in the direction of the inequalities, where a single misplaced comparison would change the selected derivation.

\subsection{Conclusion}

We have studied what the reliability component of a Z-weight contributes at the context-free level. The answer depends on how the reliability is read. For every positive threshold only finitely many weights are relevant, and this finiteness makes the level languages and the existential filters context-free, linear for linear Z-gram\-mars and deterministic context-free for deterministic Z-push\-down automata. The selection filter behaves differently. When the credible-grade threshold is at least the reliability threshold it collapses to the level language, and when $\theta<\rho$ the filters of context-free Z-gram\-mars are exactly the languages of the finite difference hierarchy over $\CF$, which is the Boolean hierarchy over the context-free languages of \citet{Yamakami2014}, with the analogous statement for linear Z-gram\-mars and $\LIN$. Linear Z-gram\-mars in which no word has more than two derivation trees therefore generate $\{a^nb^nc^n:n\ge1\}$, and the emptiness and finiteness of filters, which are decidable for context-free languages, become undecidable, whereas membership remains decidable in cubic time. Deterministic Z-push\-down automata and unambiguous Z-gram\-mars stay within $\DCFL$ and the unambiguous context-free languages, respectively, with decidable emptiness, which locates the source of the additional capacity in the competition between derivations of the same word.

For a reasoning system that derives graded conclusions from rules of limited reliability, the three readings correspond to three policies, and the results above say what each of them costs. A system that folds the reliability into the grade, or that accepts a conclusion as soon as some analysis is both credible and reliable, behaves monotonically, since adding a rule can only add conclusions, and its set of accepted conclusions remains context-free with decidable emptiness. A system that commits to its most credible analysis and then asks whether this analysis is reliable gives up monotonicity, because a new rule that is more credible but less reliable withdraws conclusions that were accepted before (Example~\ref{ex:selection}). Each individual conclusion can still be checked in cubic time, whereas it is undecidable whether such a system accepts anything at all, and this price is paid as soon as two analyses of the same input compete. Where every input has a single analysis, the existential and the selection policies coincide.

The results have limitations that should be stated plainly. They hold for weights in $(0,1]^2$, for grammars and automata with finitely many productions and transitions, and for positive thresholds, and Lemma~\ref{lem:finite}, on which everything rests, uses all of these conditions. The characterization concerns the crisp languages obtained by thresholds and says nothing about the value functions themselves beyond Lemmas~\ref{lem:gramaut} and~\ref{lem:cnf}. The position of the filter class inside $\Bool(\CF)$ is characterized as a difference hierarchy, but whether that hierarchy exhausts $\Bool(\CF)$ is left open, as discussed after Proposition~\ref{prop:closure}.

Several questions remain open, all of them about the context-free level itself. The first concerns strictness: the first two levels differ, as $\{a^nb^nc^n : n\ge1\}$ shows, but we do not know whether the levels $\Dk{k}(\CF)$ and $\Dk{k}(\LIN)$ form a strict hierarchy in $k$, which would make the number $|W_\theta|$ of weight values a resource of Z-gram\-mars rather than a by-product of the proof. The second concerns union: by Proposition~\ref{prop:closure}, the filter class is closed under union if and only if it coincides with $\Bool(\CF)$, and in particular we leave open, as discussed after that proposition, whether every intersection of two context-free languages is a filter; a positive answer would place the degree-languages of \citet{Wotschke1977} and our filters in the same class, whereas a negative one would separate two mechanisms that so far look alike. The third concerns the position of the linear filter class: $\Dom(\LIN)$ is properly contained in $\Dom(\CF)$ by Proposition~\ref{prop:closure}(d), with a language of \citet{Terrier1995} as an explicit witness, but we do not know whether $\Dom(\LIN)$ exhausts $\Bool(\LIN)$; the results of \citet{KutribMalcherWotschke2008} place $\Dom(\LIN)$ among the closures of $\LIN$ under intersection and complementation without deciding this question, as discussed after Proposition~\ref{prop:closure}. Closure of the filter class under concatenation, Kleene star and non-erasing homomorphisms has not been examined, and the quantitative side of Proposition~\ref{prop:det} is only partly settled: ambiguity two is necessary and sufficient to leave the context-free languages, but the least ambiguity of a Z-gram\-mar that reaches a given higher level of the hierarchy is not known.

\section*{CRediT authorship contribution statement}
\textbf{Sherzod Turaev:} Conceptualization, Methodology, Formal analysis, Investigation, Software, Visualization, Writing -- original draft, Writing -- review \& editing. \textbf{Nor Haniza Sarmin:} Validation, Writing -- review \& editing. \textbf{Wan Heng Fong:} Validation, Writing -- review \& editing.

\section*{Declaration of competing interest}
The authors declare that they have no known competing financial interests or personal relationships that could have appeared to influence the work reported in this paper.

\section*{Funding}
This research did not receive any specific grant from funding agencies in the public, commercial, or not-for-profit sectors.

\section*{Data availability}
No data were used for the research described in the article. The scripts that verify the constructions and the examples by exact rational arithmetic, together with their output, are openly available in Zenodo at \url{https://doi.org/10.5281/zenodo.25364399} \citep{TuraevSarminFong2026code}.

\section*{Declaration of generative AI and AI-assisted technologies in the manuscript preparation process}
During the preparation of this work the authors used Claude (Anthropic) to assist with language editing and the refinement of draft passages, with literature searches and the retrieval and verification of bibliographic records, and with the code that draws the figures. The mathematical results, their proofs, and the interpretation of the work are the authors' own. After using this tool, the authors reviewed and edited the content as needed and take full responsibility for the content of the published article.

\section*{Acknowledgments}
The authors gratefully acknowledge the Center for Artificial Intelligence and Digital Innovation and the Research and Innovation Office at UAE University for their institutional support, including the computational facilities, library access, and infrastructure that enabled the literature review and the computational verification underlying this work.

\end{document}